\documentclass[apj,twocolumn,numberedappendix]{openjournal}
\usepackage{natbib} 
\usepackage[dvipsnames]{xcolor}
\usepackage{aas_macros} 
\usepackage{amssymb}
\usepackage{amsmath}
\usepackage{hyperref}
\hypersetup{colorlinks=true,linkcolor=blue,citecolor=blue,filecolor=blue,urlcolor=blue}
\usepackage[caption=false]{subfig}
\usepackage{soul}
\usepackage{xspace}
\usepackage{array}[=2016-10-06]
\newlength{\manuscripttablewidth}
\newlength{\regfeaturewidth}
\usepackage{multirow}
\usepackage{booktabs}
\usepackage{savesym}
\savesymbol{tablenum}
\usepackage{siunitx}
\usepackage{pifont}
\restoresymbol{SIX}{tablenum}

\DeclareSIUnit\Msun{\ensuremath{M_\odot}}
\DeclareSIUnit\Zsun{\ensuremath{Z_\odot}}
\DeclareSIUnit\hred{\ensuremath{\textit{h}}}

\newcommand{\angstrom}{\text{\normalfont\AA}}

\renewcommand{\ApjSectionpenalty}{10000}

\begin{document}
\title{Subgrid Invariant Simulation Inference of Lyman Continuum Escape Utilizing Nebular Diagnostics\vspace{-15mm}}

\author{Larrance Xing$^{1}$, Nicholas Choustikov$^{2,3}$, 
Harley Katz$^{1,4}$,
Taysun Kimm$^{5}$,
Oscar Agertz$^{6}$,
Kosei Matsumoto$^{7}$,
Francisco Rodriguez Montero$^{4}$,
Martin P. Rey$^{8}$,
and Richard Stiskalek$^{9,10}$}
\thanks{E-mail: \href{mailto:larrance@uchicago.edu}{larrance@uchicago.edu}}

%List of institutions
\affiliation{$^{1}$Department of Astronomy \& Astrophysics, University of Chicago, 5640 S Ellis Avenue, Chicago, IL 60637, USA}
\affiliation{$^{2}$Kavli Institute for Cosmology, University of Cambridge, Madingley Road, Cambridge CB3 0HA, UK}
\affiliation{$^{3}$Institute of Astronomy, University of Cambridge, Madingley Road, Cambridge CB3 0HA, UK}
\affiliation{$^{4}$Kavli Institute for Cosmological Physics, University of Chicago, Chicago IL 60637, USA}
\affiliation{$^{5}$Department of Astronomy, Yonsei University, 50 Yonsei-ro, Seodaemun-gu, Seoul 03722, Republic of Korea}
\affiliation{$^{6}$Lund Observatory, Division of Astrophysics, Department of Physics, Lund University, Box 43, SE-221 00 Lund, Sweden}
\affiliation{$^{7}$Sterrenkundig Observatorium, Department of Physics and Astronomy, Universiteit Gent, Krijgslaan 281 S9, B-9000 Gent, Belgium}
\affiliation{$^{8}$University of Bath, Department of Physics, Claverton Down, Bath, BA2 7AY, UK}
\affiliation{$^{9}$Astrophysics, University of Oxford, Denys Wilkinson Building, Keble Road, Oxford, OX1 3RH, UK}
\affiliation{$^{10}$St John's College, University of Oxford, St Giles', Oxford, OX1 3JP, UK}

% Abstract of the paper
\begin{abstract}
\noindent Inferring the Lyman Continuum (LyC) escape fraction ($f_\mathrm{esc}$) of high-redshift galaxies is crucial for identifying the sources of reionization. Because direct measurements of $f_\mathrm{esc}$ are impossible at high redshift due to intervening neutral hydrogen in the intergalactic medium (IGM), numerous diagnostics have instead been proposed to infer $f_\mathrm{esc}$ indirectly. Many such diagnostics have been developed using numerical simulations of galaxy formation; however, it remains unknown whether these theoretically-motivated calibrations are invariant to subgrid physics. Using MEGATRON, a suite of cosmological radiation hydrodynamics simulations of high-redshift galaxies, we aim to develop theoretical models for inferring $f_\mathrm{esc}$ that remain invariant to the range of subgrid choices implemented in the simulation suite. We investigate quantities traditionally used for indirectly inferring $f_\mathrm{esc}$ and find trends that are not robust to subgrid prescriptions. Experimenting with nebular diagnostics, we find that while electron densities inferred using the [O~{\small II}]~3728/3726, [S~{\small III}]~33/18, and [O~{\small III}]~88/52 electron density diagnostics correlate with $f_{\rm esc}$, the relations exhibit substantial scatter. For this reason we derive non-linear multivariate models with either UV, optical, mid-infrared, or far-infrared emission lines. While these perform better, none of the models for quantitatively inferring $f_{\rm esc}$ are robust to variations in star formation and feedback physics that vary across subgrid prescriptions. In contrast, we find that classification models incorporating electron density and ionization parameter nebular diagnostics that separate leakers ($f_\mathrm{esc} \geq 0.1$) from non-leakers are robust to various subgrid prescriptions. Finally, we apply our classifier to 19281 galaxy spectra from the DESI survey, and find that $\lesssim 3 \%$ of galaxies have $f_\mathrm{esc} \geq 0.1$. The DESI galaxies classified as leakers tend to be low-mass, dust- and metal-poor dwarf galaxies, which motivates targeted follow-up spectroscopy to directly detect LyC leakage.

\end{abstract}

%%%%%%%%%%%%%%%%% BODY OF PAPER %%%%%%%%%%%%%%%%%%

\section{Introduction}
\label{sec:introduction}
After recombination at roughly $z \sim1100$, most of the hydrogen content in the intergalactic medium (IGM) was neutral. However, by $z\sim5.3$, the IGM is observed to be nearly entirely ionized \citep{Keating:2020,Becker:2021,Bosman_2022}. As such, an epoch of reionization must have occurred between $z=1100$ and $z=5.3$, during which a sufficient number of ionizing photons are supplied to reionize the IGM and balance recombinations. This epoch has since been measured to have occurred between $z \sim 6-10$ using a combination of Gunn-Peterson troughs, detections of $\rm Ly\alpha$ emitting galaxies, and CMB measurements, among other methods \citep[e.g.][]{2001AJ....122.2850B,2006AJ....132..117F,Stark:2010,Pentericci:2011,Davies:2018,Mason:2018,Mason:2019,Durovcikova:2020,2020A&A...641A...6P,Kageura:2025,Meyer:2025}.

It has long been hypothesized that star-forming galaxies are responsible for supplying the ionizing photons that drove reionization due to their prevalence at high redshifts \citep[e.g.][]{2026OJAp....966816A,2026arXiv260416666M,2025ApJ...992...63W,2023MNRAS.518.6011D,2026MNRAS.546f2267C} as well as the low abundance of quasars at $z \gtrsim 6$ \citep[e.g.][]{Barkana_2001,2012ApJ...752L...5B,Robertson_2015,2019ApJ...879...36F,Kulkarni_2019}. However, in order to prove that galaxies provided the bulk of the ionizing photons for reionization, it is necessary to first determine whether a sufficient fraction of galaxy-emitted photons escape into the IGM. Thus, to connect the history of cosmic reionization to the physical nature of the first galaxies, it is crucial to obtain robust estimates of the fraction of hydrogen-ionizing photons produced within a galaxy that escape into the IGM, $f_\mathrm{esc}$. Typically, an average $f_\mathrm{esc}$ of $\sim5-20\,\%$ is considered sufficient for galaxies to drive reionization \citep[e.g.][]{Robertson_2015,Rosdahl_2022}.

To this end, extensive work has been done to estimate $f_\mathrm{esc}$ for observed galaxies. At low redshifts ($z\lesssim0.4$), it is possible to measure $f_\mathrm{esc}$ directly \citep[e.g.][]{Bergvall2006A&A...448..513B,Leitet_2013,Borthakur_2014,Izotov_2016,2016ApJ...823...64L,2022ApJS..260....1F}. However, direct measurements of $f_\mathrm{esc}$ for high-redshift galaxies are impossible due to the neutral hydrogen in the IGM strongly attenuating the escaping ionizing flux \citep[e.g.][]{2008MNRAS.387.1681I,2014MNRAS.442.1805I}. As a result, the determination of $f_\mathrm{esc}$ for high-redshift galaxies has instead relied on a combination of low-redshift galaxy samples, indirect diagnostics, and theoretical modeling \citep[e.g.][]{2025ARA&A..63...45J}.

A large variety of indirect diagnostics for $f_\mathrm{esc}$ have been proposed and utilized, including nebular excitation line ratios such as $\mathrm{O32}={\rm ([O~{\small III}]~\lambda4959+[O~{\small III}]~\lambda5007)/[O~{\small II}]~\lambda\lambda3727}$ \citep[e.g.][]{2013ApJ...766...91J, Nakajima_2014, 2016MNRAS.461.3683I}, HI and low-ionization absorption-line covering fractions \citep[e.g.][]{2011ApJ...730....5H,2018A&A...616A..30C}, Ly$\alpha$ equivalent widths and line profiles \citep[e.g.][]{Verhamme_2015,2018MNRAS.478.4851I}, Ly$\alpha$ morphology \citep[e.g.][]{2024MNRAS.532.2463C,Saldana-Lopez:2025}, UV continuum slopes \citep{Chisholm_2022}, star-formation rates \citep[e.g.][]{2011ApJ...730....5H,2022ApJS..260....1F}, UV attenuation \citep[e.g.][]{2022A&A...663A..59S}, Mg~II properties \citep[e.g.][]{2020MNRAS.498.2554C,2022MNRAS.515.4265K}, S~{\small II} deficits \citep[e.g.][]{2021ApJ...916....3W}, and strong C~IV emission \citep[e.g.][]{2022MNRAS.517.1098S}. Additionally, there have been attempts at constraining $f_\mathrm{esc}$ using SED fitting codes \citep[e.g.][]{2026A&A...707A.352G,2026ApJ..1000..111P,2026MNRAS.549ag984S}. Although several of these diagnostics have been shown to correlate statistically with $f_\mathrm{esc}$, no single observable has been able to robustly predict $f_\mathrm{esc}$ with low scatter \citep[e.g.][]{2019MNRAS.483.5223B,2022ApJS..260....1F}. Instead, it appears that $f_\mathrm{esc}$ depends on a multitude of physical galaxy properties as well as the recent star formation history \citep[e.g.][]{2023MNRAS.518..270K,choustikov2026anatomylycescapemegatron}, the coupling of various feedback processes \citep[e.g.][]{Carr:2025,Carr:2025b,Flury:2025,Farcy:2025}, morphology \citep[e.g.][]{2024MNRAS.531.3406B}, and viewing angle \citep[e.g.][]{2008ApJ...672..765G,2009ApJ...693..984W,Paardekooper_2015,Trebitsch_2017,2024MNRAS.532.2463C,2026MNRAS.546ag211E}. As a result, recent studies have combined observables relating to several galaxy physical properties. This has led to the development of numerous multivariate models based on simulations \citep[e.g.][]{2022A&A...663A..66M, choustikov2024physicsindirectestimatorslyman, 2026arXiv260614671S} as well as those empirically calibrated on the Low-redshift Lyman Continuum Survey \citep{jaskot2024multivariatepredictorslycescape,jaskot2024multivariatepredictorslycescapeb,2023A&A...672A.155M}.

In addition to empirically-determined  $f_\mathrm{esc}$ diagnostics, numerical simulations of galaxy formation coupled with radiative transfer post-processing provide an alternative framework for investigating LyC escape \citep[e.g.][]{2014ApJ...788..121K,Xu_2016,Trebitsch_2017,Trebitsch_2021,Rosdahl_2018,Rosdahl_2022,Ma_2020,Kannan_2021,Kannan_2025,Yeh:2023,2024MNRAS.531.3406B,Farcy:2025,choustikov2026anatomylycescapemegatron}. By identifying statistical correlations between synthetic observables and simulated escape fractions, studies have developed indirect diagnostics based on metal-line emission \citep{2020MNRAS.498..164K,2020ApJ...902L..39B,2022MNRAS.515.4265K,2023MNRAS.518..270K}, Ly$\alpha$ emission \citep{2022A&A...663A..66M,2024MNRAS.532.2463C}, and combinations of spectral and galaxy properties \citep{choustikov2024physicsindirectestimatorslyman,choustikov2026anatomylycescapemegatron}. There have also been simulation-based approaches that infer LyC leakage directly from photometry \citep{2025MNRAS.537.2273C,2026arXiv260614671S}. However, the apparent efficacy of a diagnostic within a numerical simulation may not necessarily translate to real galaxies, because numerical simulations cannot resolve the full dynamic range where photons are emitted by individual stars to the virial radius of haloes where ionizing photons leak into the IGM. Simulations of individual molecular clouds can achieve higher spatial resolution, allowing ionizing photon escape from star-forming regions to be studied in more detail \citep[e.g.][]{Kim:2019,Kimm_2019,Kimm_2022,Kakiichi:2021,menon2024burstsstarformationradiationdriven}. However, this does not generalize to the scale of galaxies. For this reason, simulations must rely on subgrid models that attempt to capture the physical processes such as stellar formation and feedback that cannot be resolved by the simulations. The choice of subgrid models, however, may impact the derived $f_\mathrm{esc}$ estimators. The high computational expense of high-redshift galaxy simulations prevents the systematic investigation of multiple subgrid models. Furthermore, subgrid models have been tuned to match a variety of scaling relations at low redshift, such as the low-redshift stellar mass function and galaxy sizes \citep[see Section~2.1 of][]{2015MNRAS.446..521S}, yet agreement with low-redshift observations does not uniquely determine the subgrid model. For this reason, the sensitivity of theoretical $f_\mathrm{esc}$ diagnostics to subgrid modeling choices has remained relatively unexplored. In this work, we use mock spectra from four physics variants of the MEGATRON cosmological simulations \citep{katz2025megatronreproducingdiversityhighredshift,Katz_2026} to constrain the impact of subgrid modeling on $f_\mathrm{esc}$. In doing so, we can not only test how well $f_\mathrm{esc}$ can be predicted using galaxy spectra, but also assess the effect of varying subgrid models. After constructing the models, we further apply them to observations and identify characteristics of potential leakers.

This paper is arranged as follows. We describe the numerical simulations and machine-learning methods used in Section \ref{sec:methods}. We then present our results in Section \ref{sec:results} and discuss the implications of our results as well as how they compare with other $f_\mathrm{esc}$ models in Section \ref{sec:discussion} before concluding in Section \ref{sec:conclusions}.

\section{Numerical Methods}
\label{sec:methods}

\subsection{Numerical Simulations}
For this work, we utilize the high-redshift suite of the MEGATRON simulations \citep{Katz_2026,katz2025megatronreproducingdiversityhighredshift,Rey2026,Cadiou2026}. These runs are well suited to our investigations because they achieve high spatial resolution ($\sim 5$~pc~$h^{-1}$) and directly couple a non-equilibrium chemistry network—tracking primordial elements, metals, and molecular species—with multi-frequency radiative transfer. This setup enables the self-consistent, forward modeling of synthetic galaxy spectra directly from the simulations, as is done in \cite{2026OJAp....958199C}. An overview of the code's numerical methods and setup can be found in \cite{katz2025megatronreproducingdiversityhighredshift} and \cite{Katz_2026}. One of our primary goals is to understand whether the relationships between various models and $f_{\rm esc}$ remain robust across different ISM conditions produced by variations in subgrid prescriptions. As such, we consider the four high-redshift simulations that are initialized from identical initial conditions, but each adopt an alternative subgrid model for star formation, stellar feedback, and stellar population synthesis. The four models are:
\begin{enumerate}
    \item \textbf{Efficient star formation}: this ``vanilla'' setup features the highest efficiency for converting gas into stellar mass. Feedback is the weakest among all four runs, meaning that star formation continues without strong regulation and produces very massive galaxies at high redshift. 
    \item \textbf{Bursty star formation}: within this setup, the specific energy injected per core-collapse supernova event is amplified by a factor of five relative to the efficient star formation run. This stronger feedback better regulates total stellar mass growth and drives episodic bursts in the star formation histories. 
    \item \textbf{Variable IMF}: this prescription implements a stellar IMF whose high-mass slope varies as a function of the local gas density and metallicity \citep{Marks2012}. In addition, a fraction of the massive star population terminates in hypernova explosions, injecting $10-40\times10^{51}$~ergs per event into the surrounding medium. While the slope at the upper end of the IMF adjusts dynamically, the maximum stellar mass cutoff is held fixed at 120~M$_{\odot}$. Synthetic stellar spectra for this model are computed using Starburst99 \citep{Leitherer1999}, compared to the other models that use BPASS \citep{Eldridge2017,Stanway2018}.
    \item \textbf{HN, High $\boldsymbol{\epsilon_{\mathrm{ff}}}$}: the fourth model allows stars to form out of lower-density gas at a substantially elevated efficiency, adopting an efficiency per free-fall time of 100\%. This configuration induces rapid, bursty star formation episodes and produces an interstellar medium with somewhat lower ambient gas densities. As with the variable IMF model, a fraction of massive stars explode as hypernovae. Out of the four variations, this model achieves the strongest regulation of total galaxy stellar mass.  
\end{enumerate}

\subsection{Mock Observations}
The on-the-fly radiative transfer and non-equilibrium chemistry allow us to directly predict the spectrum of each galaxy in the simulation. In total the MEGATRON simulations produce $>175,000$ individual angle-averaged galaxy spectra accounting for stellar continuum, nebular continuum, and nebular line emission. For this work, we consider all galaxy spectra at $z>8.5$.

We emphasize that all spectra in our library neglect dust attenuation. Most galaxies in MEGATRON are relatively low-mass systems and are not intrinsically dusty \citep[e.g.][]{R_my_Ruyer_2014,De_Vis_2016,De_Vis_2017,Cigan_2021}. This choice implicitly assumes that when comparing with observational data, we can correctly dust-correct the observed spectrum. 

In addition to spectra, MEGATRON supplies various physical parameters of simulated galaxies that cannot be directly observed (e.g. stellar mass, halo mass, gas mass, star formation rate, etc.). We briefly discuss below how $f_{\rm esc}$ correlates with these intrinsic galaxy properties; however, we are primarily interested in $f_{\rm esc}$ diagnostics that can be applied directly to observed spectra. For this reason, we consider a variety of emission line luminosities and equivalent widths across the UV, optical, mid-infrared, and far-infrared wavelength ranges. We adopt catalog values of the rest-frame UV continuum slope ($\beta$) and absolute magnitude measured at 1500~\AA~(${\rm M_{UV,1500}}$). The UV continuum slope is defined such that $f_\lambda\propto\lambda^\beta$, where $f_\lambda$ is the continuum flux density per unit wavelength. The catalog values of $\beta$ are measured by applying a power law fit to the rest-frame wavelength interval $1350$--$2700\,\text{\AA}$ of the simulated spectra, including both stellar and nebular continua but excluding nebular emission lines; dust attenuation is excluded. The procedure is outlined in \citealt{2026MNRAS.548ag808S}, as described for MEGATRON by \citet{Katz_2026}. We deliberately exclude Ly$\alpha$ from our observable list despite MEGATRON providing values of intrinsic Ly$\alpha$ emission. We do so because Ly$\alpha$ scatters strongly in neutral gas and is very sight-line dependent \citep[e.g.][]{Verhamme:2006,Blaizot:2023}, so observed Ly$\alpha$ likely differs substantially from the intrinsic value. A full list of all observables considered in this work is tabulated in Table \ref{tab:all_observables}. 

Finally, we also consider nebular diagnostics. Nebular diagnostics probe key physical properties of the ISM such as density, temperature, ionization parameter, and/or pressure \citep{2019ARA&A..57..511K}. Although LyC escape is directly dictated by the distribution of neutral gas, the physical properties within ionized gas may be shaped by the same physical processes that regulate LyC escape. \cite{choustikov2024physicsindirectestimatorslyman} have also shown that beyond probing the stellar populations that produced LyC photons, the best diagnostics of $f_\mathrm{esc}$ must carry information about the ISM. Therefore, certain nebular diagnostics may serve as indirect tracers of LyC escape. This is further supported by \cite{choustikov2026anatomylycescapemegatron}, which showed that the O~{\small II} density diagnostic is a potential indicator for $f_\mathrm{esc}$. As such, for our models, we use nebular diagnostics as ``engineered features'' in addition to the observable properties described above. More specifically, we consider density and ionization parameter sensitive line ratios as given in \cite{2019ARA&A..57..511K}. Temperature sensitive line ratios could also provide complementary information about the ISM that may further constrain ionizing photon leakage. However, the emission lines used in those ratios are typically more challenging to observe, and we will leave the study of the predictive power of temperature diagnostics to future work. A full list of these features is provided in Table \ref{tab:kewley_diagnostics}.

\subsection{LyC Escape Fractions}
For each MEGATRON galaxy we also compute the LyC escape fraction. For this work, we consider the angle-averaged $f_{\rm esc}$, which is the quantity relevant for reionization, rather than the line-of-sight escape fraction $f_{\rm esc,los}$ which is what can be observed for individual galaxies at low redshift. Importantly, LyC escape is highly anisotropic, so $f_{\rm esc}$ and $f_{\rm esc,los}$ can differ substantially \citep{2008ApJ...672..765G}. 

Escape fractions are computed with the Monte Carlo Radiative Transfer code RASCAS \citep{Rascas2020}. For each galaxy, we randomly assign photons with a wavelength of 900 angstroms to star particles based on their ionizing luminosity. We use the maximum of either $500\times N_*$ or 100,000 photon packets ($N_*$ is the number of star particles). The packets are propagated through the simulated gas until they are absorbed by neutral hydrogen, dust, or cross a spherical boundary at $0.75R_\mathrm{vir}$, where $R_\mathrm{vir}$ is the virial radius of the halo. We measure $f_{\rm esc}$ to be the fraction of packets that escape through the spherical boundary. Although dust absorption is excluded from the construction of synthetic spectra, it is included for measuring $f_{\rm esc}$. We employ the prescription used in the simulations, combining the BARE-GR-S grain composition of \citet{Zubko_2004} with the metallicity-dependent dust-to-gas mass ratio of \citet{R_my_Ruyer_2014}.

\begin{table*}[t]
\tabletypesize{\small}
\setlength{\manuscripttablewidth}{\linewidth}
\centering
\caption{Full set of observables used in this work. Ly$\alpha$ is deliberately excluded.}
\label{tab:all_observables}
\small
\renewcommand{\arraystretch}{1.2}
\begin{tabular}{@{}>{\raggedright\arraybackslash}p{2.9cm}>{\raggedright\arraybackslash}p{\dimexpr\manuscripttablewidth-2.9cm-2\tabcolsep\relax}@{}}
\toprule
Category & Observables \\
\midrule
UV emission &
N~{\small V} $\lambda1239$, N~{\small V} $\lambda1243$,
[N~{\small IV}] $\lambda1483$, N~{\small IV}] $\lambda1486$,
C~{\small IV} $\lambda1548$, C~{\small IV} $\lambda1550$,
He~{\small II} $\lambda1640$,
O~{\small III}] $\lambda1661$, O~{\small III}] $\lambda1666$,
N~{\small III}] $\lambda1747$, N~{\small III}] $\lambda1749$,
N~{\small III}] $\lambda1750$, N~{\small III}] $\lambda1752$,
N~{\small III}] $\lambda1754$,
[C~{\small III}] $\lambda1906$, C~{\small III}] $\lambda1908$ \\

Optical emission &
[O~{\small II}] $\lambda3726$, [O~{\small II}] $\lambda3728$,
[Ne~{\small III}] $\lambda3869$, [Ne~{\small III}] $\lambda3967$,
[S~{\small II}] $\lambda4069$, [S~{\small II}] $\lambda4076$,
H$\delta$, H$\gamma$,
[O~{\small III}] $\lambda4363$, He~{\small II} $\lambda4686$,
H$\beta$,
[O~{\small III}] $\lambda4959$, [O~{\small III}] $\lambda5007$,
[N~{\small II}] $\lambda5755$,
[O~{\small I}] $\lambda6300$, [O~{\small I}] $\lambda6362$,
[N~{\small II}] $\lambda6548$, H$\alpha$,
[N~{\small II}] $\lambda6583$,
[S~{\small II}] $\lambda6716$, [S~{\small II}] $\lambda6731$,
[O~{\small II}] $\lambda7319$, [O~{\small II}] $\lambda7320$,
[O~{\small II}] $\lambda7330$, [O~{\small II}] $\lambda7331$ \\

Mid-IR emission &
[S~{\small IV}] $10\,\mu$m,
H~{\small I} $12\,\mu$m,
[Ne~{\small II}] $13\,\mu$m,
[Ne~{\small V}] $14\,\mu$m,
[Ne~{\small III}] $15\,\mu$m,
[S~{\small III}] $18\,\mu$m,
[Ne~{\small V}] $24\,\mu$m,
[O~{\small IV}] $26\,\mu$m,
[S~{\small III}] $33\,\mu$m,
[Si~{\small II}] $35\,\mu$m,
[Ne~{\small III}] $36\,\mu$m \\

Far-IR emission &
[O~{\small III}] $52\,\mu$m,
[N~{\small III}] $57\,\mu$m,
[O~{\small I}] $63\,\mu$m,
[O~{\small III}] $88\,\mu$m,
[N~{\small II}] $122\,\mu$m,
[O~{\small I}] $145\,\mu$m,
[C~{\small II}] $158\,\mu$m,
[N~{\small II}] $205\,\mu$m,
[C~{\small I}] $370\,\mu$m,
[C~{\small I}] $609\,\mu$m \\

Equivalent widths &
EW(C~{\small IV}), EW(He~{\small II}), EW(C~{\small III}]),
EW([O~{\small III}]), EW(H$\beta$), EW(H$\alpha$) \\

Continuum properties &
$\beta$, $M_{\mathrm{UV},1500}$ \\
\bottomrule
\end{tabular}
\end{table*}

\begin{table*}[t]
\tabletypesize{\small}
\setlength{\manuscripttablewidth}{\linewidth}
\centering
\caption{Nebular diagnostic features used in this work.}
\label{tab:kewley_diagnostics}
\small
\renewcommand{\arraystretch}{1.2}
\begin{tabular}{@{}
  >{\raggedright\arraybackslash}p{1.8cm}
  >{\raggedright\arraybackslash}p{2.1cm}
  >{\raggedright\arraybackslash}p{\dimexpr\manuscripttablewidth-7.4cm-6\tabcolsep\relax}
  >{\raggedright\arraybackslash}p{3.5cm}
@{}}
\toprule
Regime & Feature & Line ratio & Diagnostic class \\
\midrule
UV
& 1906/1908
& [C\,III] $\lambda1907$/C\,III] $\lambda1909$
& Electron density / ISM pressure \\

Optical
& 3728/3726
& [O\,II] $\lambda3729$/[O\,II] $\lambda3726$
& Electron density / ISM pressure \\

Optical
& 6716/6731
& [S\,II] $\lambda6716$/[S\,II] $\lambda6731$
& Electron density / ISM pressure \\

Optical
& 5007/3727
& [O\,III] $\lambda5007$/[O\,II] $\lambda\lambda3726,3729$ (O32-like)
& Ionization parameter \\

Mid-IR
& 33/18
& [S\,III] $33\,\mu$m / [S\,III] $18\,\mu$m
& Electron density / ISM pressure \\

Mid-IR
& 15/13
& [Ne\,III] $15\,\mu$m / [Ne\,II] $13\,\mu$m
& Ionization parameter \\

Mid-IR
& 10/18
& [S\,IV] $10\,\mu$m / [S\,III] $18\,\mu$m
& Ionization parameter \\

Far-IR
& 88/52
& [O\,III] $88\,\mu$m / [O\,III] $52\,\mu$m
& Electron density / ISM pressure \\

Far-IR
& 205/122
& [N\,II] $205\,\mu$m / [N\,II] $122\,\mu$m
& Electron density / ISM pressure \\

Far-IR
& 57/122
& [N\,III] $57\,\mu$m / [N\,II] $122\,\mu$m
& Ionization parameter \\
\bottomrule
\end{tabular}
\end{table*}

\section{Results}
\label{sec:results}

\subsection{Which Galaxy Properties Correlate with Escape Fraction?}
Because the MEGATRON simulations sample four different choices of subgrid models, we first explore how individual galaxy properties, spectroscopic observables, or nebular diagnostics correlate with $f_\mathrm{esc}$ and whether the trends are sensitive to subgrid physics.

\begin{figure*}
    \centering
    \includegraphics[width=\linewidth,height=0.78\textheight,keepaspectratio]{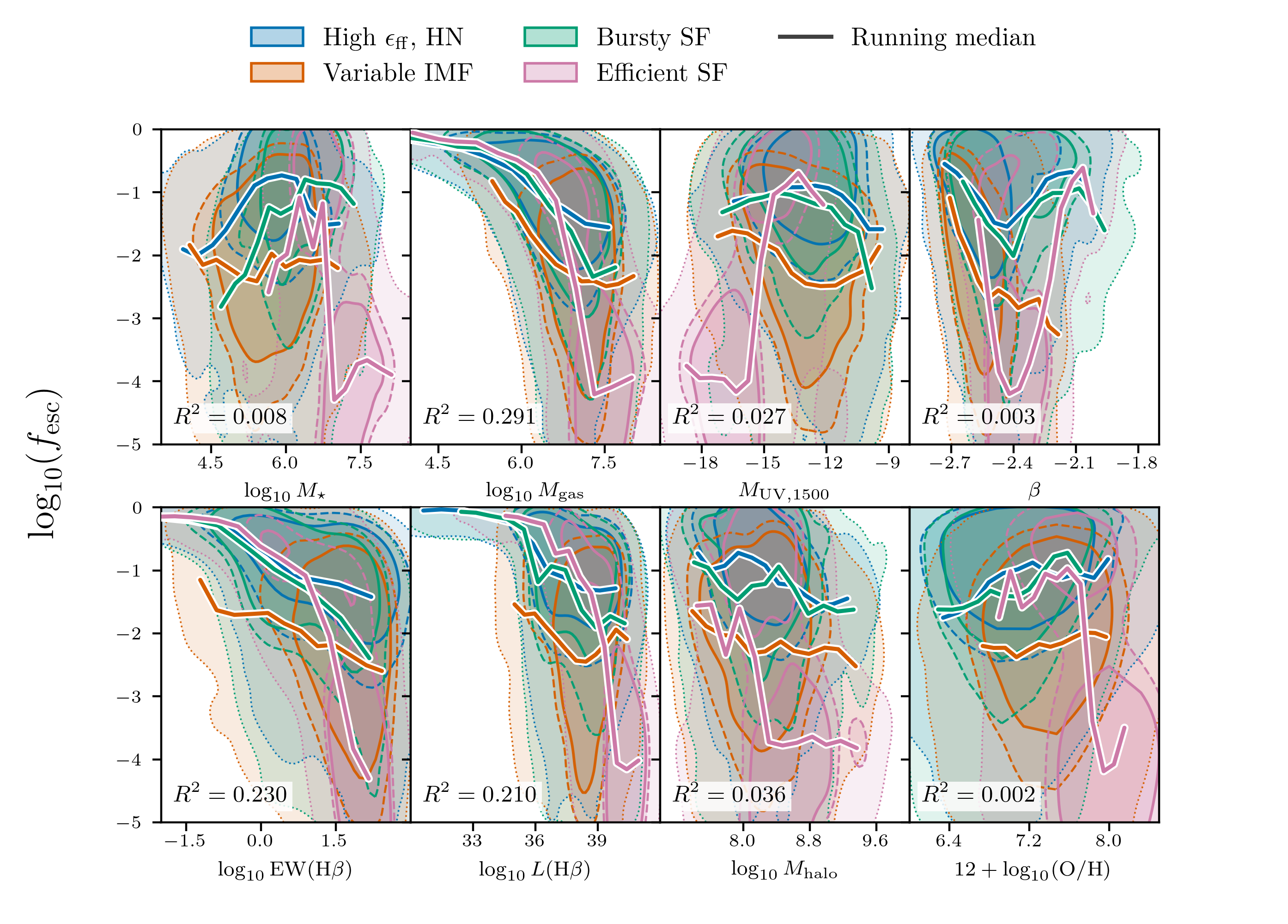}
    \caption{Correlation between galaxy properties and observables with $\log_{10}(f_\mathrm{esc})$. We plot $\log_{10}(f_\mathrm{esc})$ against various galaxy properties and indirect $f_\mathrm{esc}$ diagnostics. We provide running medians (highlighted lines) for each simulation, and show distributions using KDE contours. The solid lines, wide-dotted lines, and small-dotted lines outline contours containing 50$\%$, 68$\%$ and 95$\%$ of the galaxies of each respective variant. $M_\star$, $M_\mathrm{gas}$, and $M_\mathrm{halo}$ all have units of solar mass, EW(H$\beta$) has units of \AA, $L$(H$\beta$) has units of ergs/s. We calculate $R^2$ values in each panel and see that none of the values exceed 0.3. The inconsistent running medians across simulations and low $R^2$ values suggest that none of the plotted features correlate with $\log_{10}(f_\mathrm{esc})$ in a way that is robust to subgrid prescriptions.}
    \label{fig:all_feature_comparison}
\end{figure*}

In Figure~\ref{fig:all_feature_comparison}, we compare $\log_{10}(f_{\rm esc})$ with eight such quantities. We choose to use the coefficient of determination ($R^2$) of a linear fit to quantify the correlation of the various plotted quantities with  $\log_{10}(f_{\rm esc})$,
\begin{equation}
\label{eq:R^2}
    R^2 = 1 - \frac{\sum_i (y_i-\hat{y}_i)^2}
                       {\sum_i (y_i-\bar{y})^2},
\end{equation}
where $y_i=\log_{10}(f_{{\rm esc},i})$, $\hat{y}_i$ is the value predicted by the linear fit, and $\bar{y}$ is the sample mean. In simple terms, $R^2$ measures the fraction of the variance in $\log_{10}(f_{\rm esc})$ that can be explained by a linear fit. For each panel, we fit the plotted quantities against $\log_{10}(f_\mathrm{esc})$, using, for example, $\beta$ or $\log_{10}(M_{\rm halo})$ as the independent variable.

We restrict the linear fit and computation of $R^2$ to galaxies with $\log_{10}(f_{\rm esc})>-5$, excluding systems with escape fractions we deem to be negligible in the context of reionization. We see that for most of the plotted galaxy properties and spectroscopic observables, the resulting $R^2$ values scatter around 0-0.2, indicating that linear fits explain little of the variation in $\log_{10}(f_{\rm esc})$. Admittedly, low $R^2$ does not exclude the possibility of strong statistical correlations between quantities, particularly nonlinear correlations. However, the shape and scatter of the KDE contours in Figure~\ref{fig:all_feature_comparison} suggest that this is likely not the case.

The substantial scatter seen here is consistent with previous observational \citep{Flury_2022} and theoretical \citep{choustikov2024physicsindirectestimatorslyman} studies. The strongest correlation we find is between gas mass and $f_{\rm esc}$. This can be understood as galaxies with lower gas mass in general have lower optical depths and are more easily disrupted by stellar feedback, which results in high escape fractions in our simulations.

Second, individual simulations that employ different choices of subgrid modeling populate different regions of parameter space in these diagrams. For example, the Efficient SF run produces galaxies with the highest stellar masses, so in the top left panel of Figure~\ref{fig:all_feature_comparison}, pink contours are biased towards the right of the plot. This particular simulation also produces many UV-bright galaxies, resulting in a leftward offset in the third panel of the top row. Differences in ISM structure and assumed stellar SEDs (e.g. BPASS vs. STARBURST99) also impact the UV slopes and emission lines. As a result, the choice of subgrid models can affect both the parameter space of the physical property of galaxies and the relations between observables and $f_\mathrm{esc}$.

\begin{figure*}
    \centering
    \includegraphics[width=\linewidth,height=0.78\textheight,keepaspectratio]{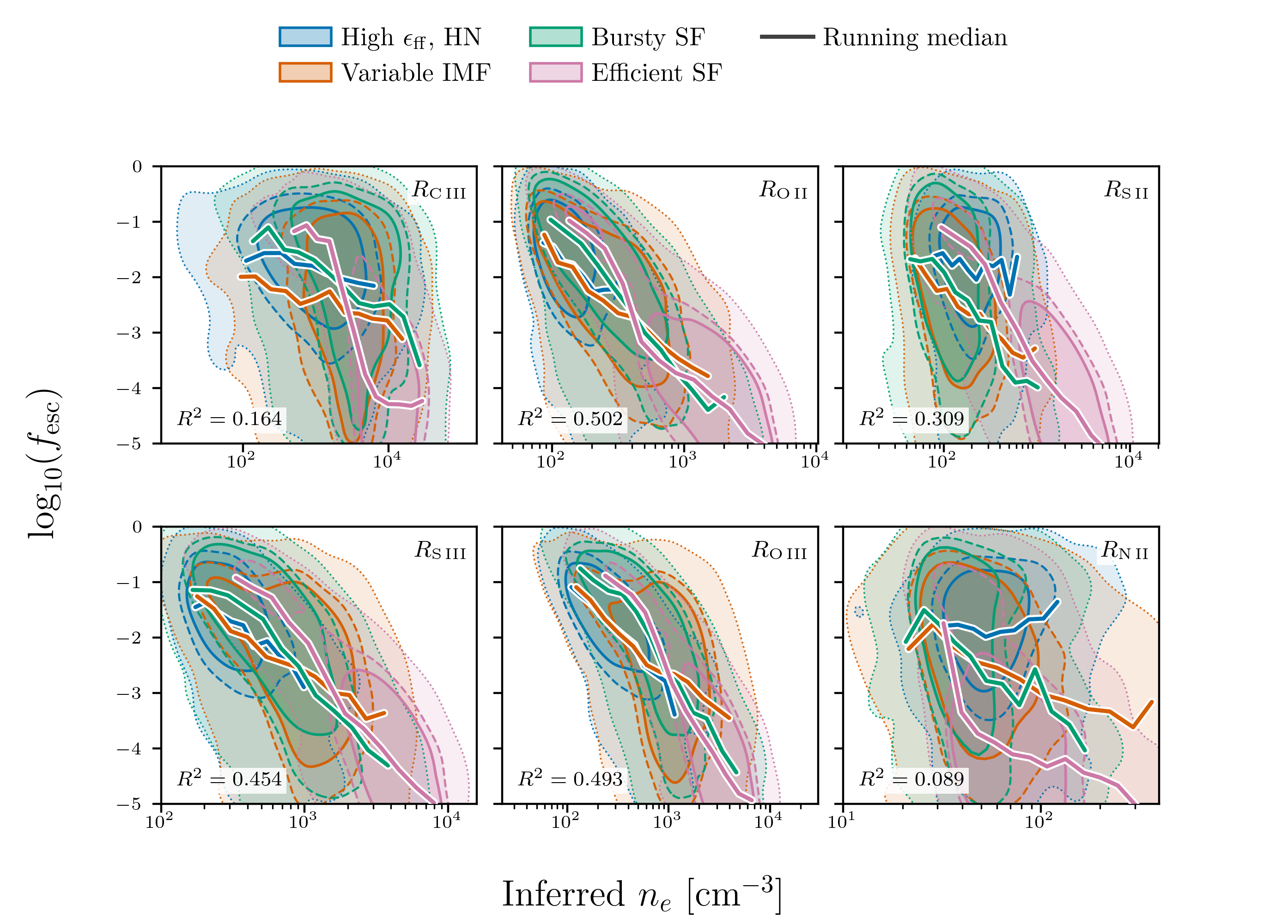}
    \caption{Correlation between diagnostic-derived electron densities and $\log_{10}(f_\mathrm{esc})$. We plot $\log_{10}(f_\mathrm{esc})$ against electron densities inferred using six nebular diagnostics of the UV, optical, mid-infrared, and far-infrared wavelength ranges. The diagnostics were all selected from \protect\cite{2019ARA&A..57..511K} and calibrated assuming a homogeneous photo-ionization model at $10^4$ K. We provide running medians (highlighted lines) for each simulation, and show distributions using KDE contours. The solid lines, wide-dotted lines, and small-dotted lines outline contours containing 50$\%$, 68$\%$ and 95$\%$ of the galaxies of each respective variant. We calculate $R^2$ values for $\log_{10}(n_e)$ against $\log_{10}(f_\mathrm{esc})$. The comparatively high $R^2$ values ($\sim0.5$) and similar running median trends across simulations in the top center panel, bottom left panel, and bottom center panel suggest that the [O~\textsc{II}], [S~\textsc{III}], and [O~\textsc{III}] electron density diagnostics may be indicators of $f_\mathrm{esc}$ that are robust to subgrid prescriptions.}
    \label{fig:density_features}
\end{figure*}

Of all the galaxy and spectral properties we tested, density-sensitive nebular diagnostics show the strongest correlations with $f_{\rm esc}$. This is consistent with the results of \citealt{choustikov2026anatomylycescapemegatron}, which show that electron density estimates inferred using the O~{\small II} doublet correlate with escape fraction. In this work, we show the correlation of electron densities inferred from six different diagnostics with escape fraction. These are shown in Figure~\ref{fig:density_features}, where we find $R^2$ values $\gtrsim 0.5$ for some of the inferred densities. Here, $R^2$ values are computed for $\log_{10}(n_e)$ against $\log_{10}(f_\mathrm{esc})$. The most interesting result is that not every density diagnostic has the same efficacy in predicting $f_{\rm esc}$. For example, the O~{\small II} optical doublet, the S~{\small III} mid-IR lines, and O~{\small III} far-IR lines exhibit the strongest correlation with $f_{\rm esc}$. Furthermore, by inspecting the running medians, we see that the correlation between $\log_{10}(f_\mathrm{esc})$ and electron densities inferred using the aforementioned diagnostics remains similar across subgrid prescriptions. In contrast, the UV C~{\small III}, optical S~{\small II}, and far-IR N~{\small II} perform significantly worse. The low $R^2$ values of the nitrogen and carbon density diagnostics can be attributed, at least in part, to the probed densities falling out of the range of the sensitivity region of these diagnostics. The [C~{\small III}] doublet is primarily sensitive for electron densities $\sim10^3$--$10^6$~cm$^{-3}$ while the [N~II] doublet is primarily sensitive for electron densities $\sim10$--$10^3$~cm$^{-3}$ \citep{2019ARA&A..57..511K}. As such, the typical electron densities over the star-forming regions in MEGATRON-simulated galaxies of $\sim300$--3000~cm$^{-3}$ fall at the lower limit of the C~{\small III} diagnostic and the upper limit of the N~{\small II} diagnostic. The poor performance of these two diagnostics is also reflected in the work of \cite{Xing_2026}, which showed that when a complex density field is present, [C~{\small III}]~1907/1909 and [N~II]~205/122 perform poorly at probing luminosity-weighted electron densities near the specified range. Optical S~{\small II} likely performs worst due to contamination from emission by diffuse ionized gas not associated with H~{\small II} regions. 

As before, individual simulations populate different regions of density space. We emphasize that the offsets themselves are not the particular problem. Rather, there may be trends in one simulation that are not observed in others. A clear example is that of S~{\small II} density that shows a different correlation with $f_{\rm esc}$ depending on subgrid model. Electron densities inferred using the [O~{\small II}]~3728/3726, [S~{\small III}]~33/18, and [O~{\small III}]~88/52 potentially correlate with $f_{\rm esc}$ in a subgrid invariant manner. Nevertheless, scatter is still significant.

\begin{figure*}
    \centering
    \includegraphics[width=\linewidth,height=0.78\textheight,keepaspectratio]{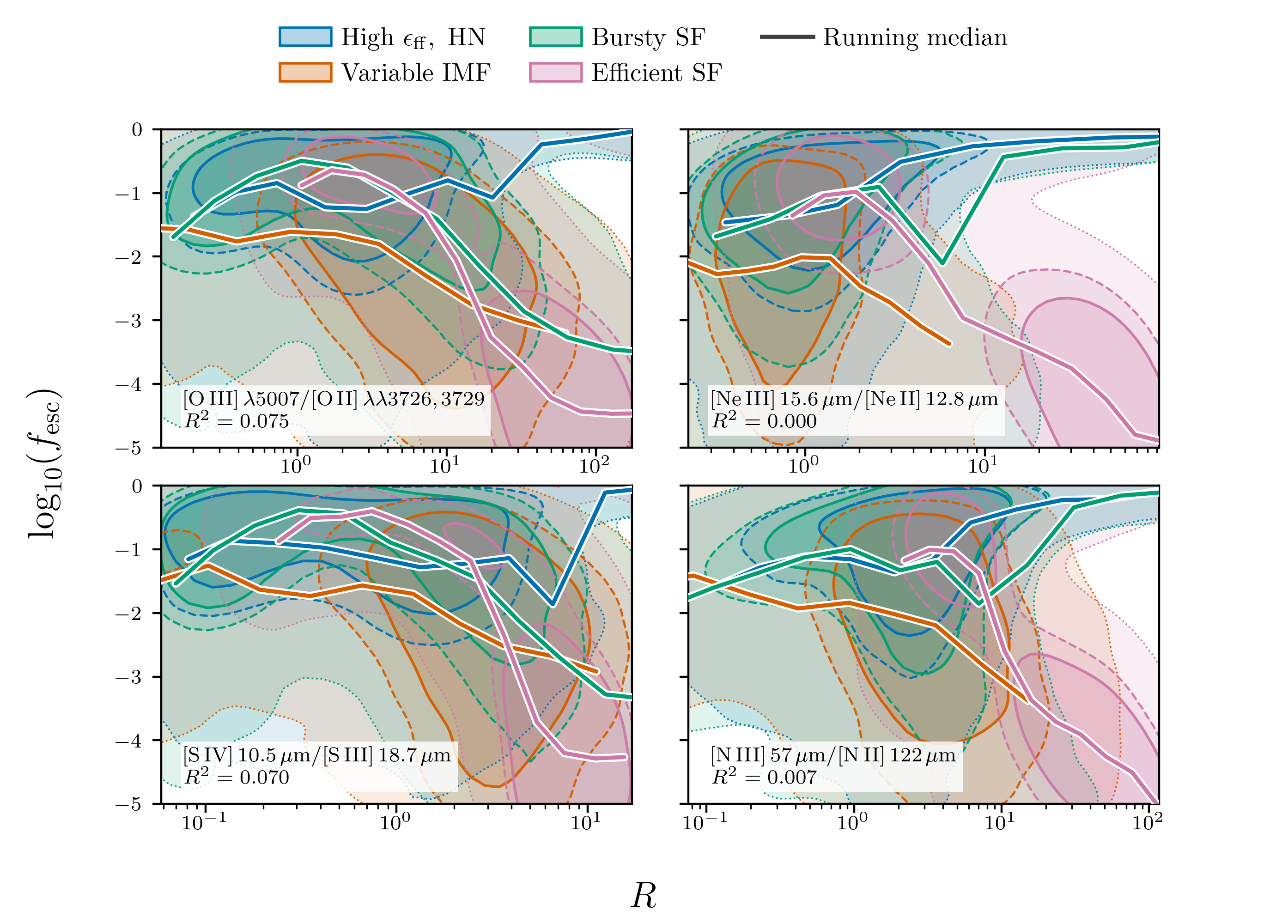}
        \caption{Correlation between galaxy properties and ionization parameter diagnostics. We plot $\log_{10}(f_\mathrm{esc})$ against four nebular diagnostics that probe ionization parameter. We provide running medians (highlighted lines) for each simulation, and show distributions using KDE contours. The solid lines, wide-dotted lines, and small-dotted lines outline contours containing 50$\%$, 68$\%$ and 95$\%$ of the galaxies of each respective variant. $R^2$ values for $\log_{10}(R)$ against $\log_{10}(f_\mathrm{esc})$ are provided as a metric for assessing correlation. We highlight that the inconsistent running medians across simulations and low $R^2$ values ($<0.1$) demonstrate the lack of subgrid invariant correlation between the plotted features and $\log_{10}(f_\mathrm{esc})$.}
    \label{fig:ion_features}          
\end{figure*}

In addition to testing the individual predictive performance of density diagnostics, we also did so for ionization parameter diagnostics. However, the results suggest that individual ionization diagnostics are poor tracers for $f_\mathrm{esc}$. In Figure~\ref{fig:ion_features}, we plot $\log_{10}(f_\mathrm{esc})$ against four diagnostic line-ratios of ionization parameter diagnostics. We note that the $R^2$ values for each diagnostic scatter around 0 and that different subgrid prescriptions exhibit drastically different trends. Here, $R^2$ values are computed for $\log_{10}(R)$ against $\log_{10}(f_\mathrm{esc})$.

Our initial analysis raises the question of whether there are any galaxy properties or spectral features that correlate with $f_{\rm esc}$, show low scatter, and are independent of choice of subgrid models. In order to confidently apply a simulation-derived diagnostic to real observations, it must be independent of reasonable subgrid modeling choices. Below, we consider multi-parameter models in an attempt to overcome the scatter caused by subgrid physics.

\subsection{Predicting Escape Fraction from Galaxy Spectra with Multivariate Models}
\label{sec:ML Methods}
Having demonstrated that no individual galaxy property or nebular diagnostic robustly predicts $f_{\rm esc}$ with minimal scatter and independently from subgrid modeling choices, we explore whether combinations of galaxy spectral features perform well enough to be applied to observational data. This is well motivated because LyC leakage depends on both the properties of the ionizing sources within galaxies and on the structure, ionization state, and, to a lesser degree, the chemical composition of the ISM. The complexity of conditions regulating LyC leakage implies that the functional form for multivariate models is difficult to guess from first principles. For this reason, we aim to develop models that can learn the arbitrary nonlinear mappings between spectral features and $f_\mathrm{esc}$. Machine learning is thus ideal for this purpose. 

We consider two complementary prediction tasks: multivariate nonlinear regression and classification. Regression allows us to test how accurately $f_\mathrm{esc}$ can be inferred, while classification tests whether a broad distinction between high and low $f_{\rm esc}$ can be made. For both regression and classification tasks done in this work, we constructed separate models that exclusively utilize spectral features and corresponding line ratios in the UV, optical, mid-infrared, and far-infrared wavelength ranges, which are designed to match the capabilities of individual telescopes (e.g. UV and optical for JWST NIRSpec at high redshift, far-IR for ALMA, and mid-IR for JWST MIRI at low redshift). For each wavelength range, we limit our models to ten spectral features. 

Because $f_\mathrm{esc}$ spans many orders of magnitude, our models are designed to predict $\log_{10}(f_\mathrm{esc})$. We consider all galaxies at $z>8.5$ with $\log_{10}(f_\mathrm{esc})>-50$. Emission-line luminosities were transformed logarithmically after imposing a numerical floor of $10^{-50}$, while continuum and equivalent-width quantities are represented in linear space. We performed the regression with these physical parameters using the ExtraTreesRegressor \citep{geurts2006extratrees} implementation in the Python Scikit-learn package \citep{pedregosa2011scikit}. We optimize hyper-parameters of our Extra Trees models using
\textsc{Optuna} \citep{akiba2019optuna}, a hyper-parameter optimization framework that identifies hyper-parameters which maximize a specified objective function. We choose our objective function to be $R^2$. Ultimately, we determine that consistently using 2000 trees, a maximum tree depth of 30, a minimum of 20 samples required to split an internal node, and a minimum of five samples per leaf yields close to optimal results for models of every wavelength range. Since tree-based models remain invariant under monotonic transformations of individual features, no standardization was applied.

We train the models in two ways: 1) pooled models where the training and test sets are drawn from the entire MEGATRON spectral library which includes all subgrid models and 2) leave-one-out models, where the training set encompasses three of the four model variations and the test set is all spectra from the left out model. For our pooled models, we used five-fold cross validation. We first randomly divided the combined pool of all galaxies of all MEGATRON physics variants into five equal-sized samples (folds) using the fixed random seed. We then train five models with each fold taking turns as the test set. We report the total out-of-fold $R^2$ score across each fold.

We note that although the combined galaxy pool includes multiple snapshots for some galaxies, this does not introduce train/test leakage. Simply put, $f_\mathrm{esc}$ and nebular lines vary on short timescales \citep{choustikov2026anatomylycescapemegatron}, so different snapshots of the same galaxy are effectively independent samples.

For classification, we label galaxies with $f_\mathrm{esc}\geq0.1$ as LyC leakers and galaxies with $f_\mathrm{esc}<0.1$ as LyC non-leakers. While arbitrary, this threshold is reasonable as both numerical simulations and semi-empirical models of reionization typically find that an average escape fraction of 10\% is enough to reionize the Universe \citep[e.g.][]{Mitra_2015,Bouwens_2015,Rosdahl_2018}. We use the ExtraTreesClassifier \citep{geurts2006extratrees} implementation in the Python Scikit-learn package \citep{pedregosa2011scikit}. Likewise, we adopt the same feature sets and hyper-parameters as for the regression; however, for the classification task, we modify the loss function so as to account for the imbalance between the leaker and non-leaker classes. As for regression, for our pooled variant classification models, we use stratified five-fold cross validation. All of the out-of-fold predictions were combined and reported in the same confusion matrix. Since non-leakers substantially outnumber leakers, we use balanced accuracy as the primary metric for classification accuracy, defined as the mean of leaker and non-leaker recall.

\begin{equation}
\mathrm{BA}=\frac{1}{2}\left(
\frac{\mathrm{TN}}{\mathrm{TN}+\mathrm{FP}}+
\frac{\mathrm{TP}}{\mathrm{TP}+\mathrm{FN}}
\right)
\end{equation}

Here, BA denotes balanced accuracy. TN and FP are the numbers of true non-leakers classified as non-leakers and leakers, respectively; FN and TP are the numbers of true leakers classified as non-leakers and leakers, respectively.

For our leave-one-out variant models, we train four models for each wavelength range. For each MEGATRON physics variant, we train regression or classification models on galaxies of the other three variants while testing exclusively on galaxies of the variant in question. We do not perform K-fold cross validation. The leave-one-out models are important for testing whether model performance remains high for subgrid physics the model has not encountered.

\subsection{Regression Models}
\label{sec:Reg Models}

As described in Section~\ref{sec:ML Methods}, we construct regression models for UV, optical, mid-infrared, and far-infrared wavelength ranges, and use ten features for each model. To determine which ten features should be included, we first train a regression model using the full set of galaxies and complete pool of spectral features/nebular diagnostics and select the 10 features with the highest feature importance as measured by the Extra Trees Regressor. The capability essentially measures the relative extent to which different features reduce prediction error within a model. We present the list of ten features for each wavelength range in Table~\ref{tab:selected_regression_features}. These sets of ten features are later used to train our main multivariate regression models. In general, this chosen set of spectroscopic properties captures $>90\%$ feature importance for each model. We note that feature importance can be ambiguous if features are not orthogonal and so in general, one may try to optimize this exercise by trying to consider which spectroscopic properties are both most important for predicting $f_{\rm esc}$ and also the easiest to observe. We leave this optimization to future work. Moreover, by selecting features based on results from all simulations, there is slight leakage of information from the training set into the test set. This does not impact our results as the choice of ten features is arbitrary and one could justifiably use every spectral property which could result in even better accuracy. Nevertheless, limiting the number of features in the model is ideal for actually applying the model to real observations. 

As can be seen in Table~\ref{tab:selected_regression_features}, independent of wavelength range, the spectral feature with the highest feature importance is a nebular diagnostic. More specifically, they are all electron density diagnostics, being [C~{\small III}]~1907/1909 for UV, [O~{\small II}]~3728/3726 for the optical, [S~{\small III}]~33/18 for mid-infrared, and [O~{\small III}]~88/52 for far-infrared. This suggests that electron density within ionized gas is consistently the strongest predictor of $f_{\rm esc}$. Furthermore, among the ten nebular diagnostics considered, only [N~{\small II}]~205/122 was excluded due to low feature importance. As shown in Figure~\ref{fig:density_features}, [N~{\small II}]~205/122 is also a density indicator, but performs significantly worse at predicting $f_\mathrm{esc}$. This is because the typical ISM densities of the star-forming regions in MEGATRON are around $\sim300~\mathrm{cm}^{-3}$, which exceeds the sensitive range of [N~{\small II}]~205/122. This is supported by the findings of \cite{Xing_2026}, which show that [N~{\small II}]~205/122 performs poorly at probing [N~{\small II}] luminosity-weighted densities at the aforementioned density regime. 

\begin{figure*}
    \centering
    \includegraphics[width=\linewidth,height=0.78\textheight,keepaspectratio]{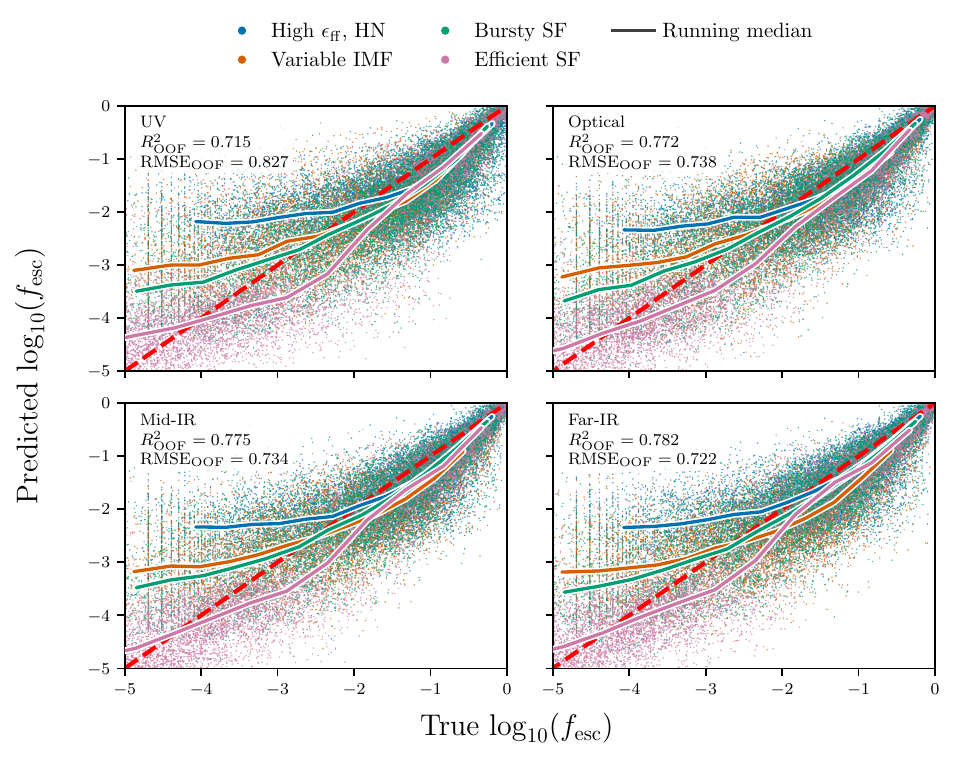}
        \caption{Comparison of true $\log_{10}(f_\mathrm{esc})$ and $\log_{10}(f_\mathrm{esc})$ predicted by Extra Trees regression models. We indicate one-to-one correlation using red dotted lines and provide running medians (highlighted lines) for each simulation. We train each model using exclusively features within the wavelength range indicated in the respective panel legend. Global out-of-fold $R^2$ and RMSE values for each model are computed and used as metrics for assessing model performance.}
    \label{fig:all_sim_regression}          
\end{figure*}

Having defined our optimal set of ten features, in Figure~\ref{fig:all_sim_regression} we show the predicted $f_{\rm esc}$ as a function of true $f_{\rm esc}$ for our pooled models. We once again adopt $R^2$ as a measure for predictive performance. $R^2$ is still computed as Eq.~\eqref{eq:R^2}, except with $\hat{y}_i$ now denoting the ExtraTrees prediction and $\bar{y}$ now denoting the mean target value in the evaluation sample. We also adopt RMSE, defined as
\begin{equation}
    \mathrm{RMSE} = \sqrt{\frac{1}{N}\sum_{i=1}^{N}\left[\log_{10} f_{\mathrm{esc},i}^{\mathrm{pred}} - \log_{10} f_{\mathrm{esc},i}^{\mathrm{true}}\right]^{2}},
    \label{eq:rmse}
\end{equation}
where $N$ is the number of galaxies in the evaluation sample and $f_{\mathrm{esc},i}^{\mathrm{true}}$ and $f_{\mathrm{esc},i}^{\mathrm{pred}}$ are the true and predicted escape fractions of the $i^{\rm th}$ galaxy. Generally, RMSE serves as a metric for quantifying the typical deviation between true values and model predictions. Because we perform regression on $\log_{10}(f_\mathrm{esc})$, RMSE thus quantifies the typical multiplicative error of the predictions of our regression models. Here, we compute $R^2$ and RMSE using all galaxies in the sample and note that excluding galaxies with $\log_{10}(f_\mathrm{esc})<-5$ leads to negligible changes ($<0.01$) in $R^2$ values. 

We see that these regressions perform significantly better than any individual galaxy property or spectral feature with $R^2$ between 0.7 and 0.8, depending on the wavelength range considered. However, looking at the running medians, all four models tend to underestimate $f_\mathrm{esc}$ for the strongest leakers. Furthermore, all models still exhibit significant scatter and provide predictions of $f_{\rm esc}$ that differ from the true values by $\sim$0.72--0.83 in log scale. Thus, the utility of these regression models to predict the $f_{\rm esc}$ of any individual galaxy is questionable. 

\begin{table*}[t]
\tabletypesize{\small}
\setlength{\manuscripttablewidth}{\linewidth}
\centering
\caption{The ten features selected for the regression models in each wavelength range, ordered from highest to lowest feature importance.}
\label{tab:selected_regression_features}
\small
\setlength{\tabcolsep}{4pt}
\renewcommand{\arraystretch}{1.2}
\setlength{\regfeaturewidth}{\dimexpr(\manuscripttablewidth-0.8cm-8\tabcolsep)/4\relax}

\newcommand{\regcell}[1]{{\centering #1\par}}

\begin{tabular}{@{}
    p{0.8cm}
    *{4}{p{\regfeaturewidth}}
@{}}
\toprule
\regcell{Rank}
& \regcell{UV}
& \regcell{Optical}
& \regcell{Mid-IR}
& \regcell{Far-IR} \\
\midrule
\regcell{1}
& \regcell{[C\,III] $\lambda1907$/C\,III] $\lambda1909$}
& \regcell{[O\,II] $\lambda3729$/[O\,II] $\lambda3726$}
& \regcell{[S\,III] $33\,\mu$m / [S\,III] $18\,\mu$m}
& \regcell{[O\,III] $88\,\mu$m / [O\,III] $52\,\mu$m} \\

\regcell{2}
& \regcell{EW(He\,II)}
& \regcell{[S\,II] $\lambda6716$/[S\,II] $\lambda6731$}
& \regcell{$M_{\mathrm{UV},1500}$}
& \regcell{$M_{\mathrm{UV},1500}$} \\

\regcell{3}
& \regcell{$\beta$}
& \regcell{$M_{\mathrm{UV},1500}$}
& \regcell{[Ne\,III] $15\,\mu$m / [Ne\,II] $13\,\mu$m}
& \regcell{[N\,III] $57\,\mu$m / [N\,II] $122\,\mu$m} \\

\regcell{4}
& \regcell{$M_{\mathrm{UV},1500}$}
& \regcell{EW(H$\beta$)}
& \regcell{[Si\,II] $35\,\mu$m}
& \regcell{[O\,I] $63\,\mu$m} \\

\regcell{5}
& \regcell{EW(C\,III])}
& \regcell{EW(H$\alpha$)}
& \regcell{H\,I $12\,\mu$m}
& \regcell{[O\,I] $145\,\mu$m} \\

\regcell{6}
& \regcell{He\,II $\lambda1640$}
& \regcell{$\beta$}
& \regcell{$\beta$}
& \regcell{$\beta$} \\

\regcell{7}
& \regcell{O\,III] $\lambda1666$}
& \regcell{[O\,III] $\lambda5007$/[O\,II] $\lambda\lambda3726,3729$}
& \regcell{[S\,IV] $10\,\mu$m / [S\,III] $18\,\mu$m}
& \regcell{[C\,II] $158\,\mu$m} \\

\regcell{8}
& \regcell{O\,III] $\lambda1661$}
& \regcell{[O\,I] $\lambda6300$}
& \regcell{[S\,IV] $10\,\mu$m}
& \regcell{[C\,I] $609\,\mu$m} \\

\regcell{9}
& \regcell{EW(C\,IV)}
& \regcell{[S\,II] $\lambda6716$}
& \regcell{[Ne\,III] $36\,\mu$m}
& \regcell{[C\,I] $370\,\mu$m} \\

\regcell{10}
& \regcell{[C\,III] $\lambda1907$ + C\,III] $\lambda1909$}
& \regcell{[S\,II] $\lambda6731$}
& \regcell{[Ne\,III] $15\,\mu$m}
& \regcell{[N\,III] $57\,\mu$m} \\
\bottomrule
\end{tabular}
\end{table*}

\subsection{Regression Generalization Test}
\label{sec:Reg Gen Test}
Although the regression models seem to perform well when trained on all the MEGATRON simulations and tested on all the MEGATRON simulations, their applicability to observational data remains unknown because we do not know which subgrid prescriptions best describe real galaxies. Therefore, it is important to determine whether the inferred models can make reliable predictions of $f_\mathrm{esc}$ independent of subgrid physics. To this end, we develop new regression models that train on all galaxies of three MEGATRON physics variants and test on all galaxies of the MEGATRON physics variant excluded in the training set. We compute the $R^2$ and RMSE values of all of our models. We note that RMSE is a more informative metric for comparing the predictive performance of pooled and leave-one-out models due to two reasons. Firstly, $R^2=1-\mathrm{RMSE}^2/\sigma_\mathrm{true}^2$ depends on the variance ($\sigma_\mathrm{true}^2$) of $\log_{10}(f_\mathrm{esc})$, so the pooled and held-out $R^2$ values are not directly comparable. In contrast, RMSE values, as metrics for measuring absolute accuracy, are directly comparable across pooled and held-out models. Secondly, RMSE is sensitive to extreme values of error, which accounts for significant over/underestimates of $\log_{10}(f_\mathrm{esc})$ that would severely bias estimates of the total ionization budget contributed by galaxies. We present the results in Table~\ref{tab:regression_generalization} and the full regression plots in Appendix~\ref{sec:appendix}. We find that relative to Figure~\ref{fig:all_sim_regression}, RMSE remains stable for some leave-one-out variants and increases significantly for others.

For the UV models in particular (the models that only incorporate UV spectral features), we see that the results split into two distinct groups. Excluding High $\epsilon_\mathrm{ff}$, HN or Bursty SF from the training set leads to RMSE values (0.83 and 0.89 dex) that barely differ from the pooled RMSE. In contrast, excluding Variable IMF or Efficient SF causes RMSE values to increase to 1.29 and 1.40 dex respectively, which represents a typical factor of $\sim20-25$ deviation in $f_\mathrm{esc}$ from the true value. In summary, the accuracy of the UV model on simulations with not previously encountered subgrid physics is very unpredictable. This suggests that UV-only models do not generalize well across different subgrid prescriptions. For the optical, mid-infrared, and far-infrared models, we see a similar pattern, albeit less extreme. That is, RMSE values remain relatively stable when High $\epsilon_\mathrm{ff}$, HN or Bursty SF are held out, but increase noticeably when Variable IMF or Efficient SF are held out. 

Ignoring the UV models, excluding Variable IMF from the training set causes the largest drop-off in model performance, with RMSE increasing by $\sim0.3-0.4$. This is very likely due to the fact that the Variable IMF model utilized a different underlying spectral library for stars (Starburst99 \citep{Leitherer1999} vs. BPASS \citep{Eldridge2017}). The second largest drop-off occurs when Efficient SF is excluded from the training set, where RMSE increases by $\sim0.2$. This is very likely related to the fact that the model has the broadest and lowest distribution of escape fractions ($\sim37\,\%$ of leaking galaxies with $f_\mathrm{esc}<10^{-4}$, compared to $\sim12\,\%$ for the other variants). Thus, when Efficient SF is held out, the model must extrapolate into an $f_\mathrm{esc}$ range that is inadequately sampled by the other MEGATRON variants. When High $\epsilon_\mathrm{ff}$, HN or Bursty SF are held out, RMSE remains unchanged to within $\sim0.04$~dex. We note that although $R^2$ decreases substantially for High $\epsilon_\mathrm{ff}$, HN, this does not indicate a substantial difference in absolute predictive accuracy. The difference is simply a consequence of the narrow $\log_{10}(f_\mathrm{esc})$ distribution. This result is interesting because the different star-formation gas density threshold that distinguishes High $\epsilon_\mathrm{ff}$, HN does not seem to overly affect predictive performance of $\log_{10}(f_\mathrm{esc})$ inference. 

Nevertheless, our generalization tests suggest that our regression models are not invariant under changes in subgrid prescriptions.  

\begin{table*}[t]
\tabletypesize{\small}
\setlength{\manuscripttablewidth}{\linewidth}
\centering
\caption{Model performances of the pooled-variant and leave-one-out Extra Trees regressors. The two adopted performance metrics are $R^2$ and RMSE. Bold values indicate the highest \(R^2\) and lowest RMSE within each variant.}
\label{tab:regression_generalization}
{\small
\renewcommand{\arraystretch}{1.15}
\begin{tabular*}{\manuscripttablewidth}{@{\extracolsep{\fill}}llcccc@{}}
\toprule
Evaluation sample & Metric & UV & Optical & Mid-IR & Far-IR \\
\midrule
\multirow{2}{*}{Pooled five-fold OOF}
  & $R^2$       & 0.715 & 0.772 & 0.775 & \textbf{0.782} \\
  & RMSE (dex)  & 0.827 & 0.738 & 0.734 & \textbf{0.722} \\
\midrule
\multirow{2}{*}{High $\epsilon_\mathrm{ff}$, HN held out}
  & $R^2$       & 0.391 & 0.528 & \textbf{0.575} & 0.537 \\
  & RMSE (dex)  & 0.831 & 0.732 & \textbf{0.694} & 0.725 \\
\midrule
\multirow{2}{*}{Variable IMF held out}
  & $R^2$       & 0.003 & 0.266 & 0.356 & \textbf{0.378} \\
  & RMSE (dex)  & 1.291 & 1.108 & 1.037 & \textbf{1.019} \\
\midrule
\multirow{2}{*}{Bursty SF held out}
  & $R^2$       & 0.575 & \textbf{0.699} & 0.684 & 0.697 \\
  & RMSE (dex)  & 0.893 & \textbf{0.751} & 0.771 & 0.755 \\
\midrule
\multirow{2}{*}{Efficient SF held out}
  & $R^2$       & 0.422 & 0.757 & 0.753 & \textbf{0.760} \\
  & RMSE (dex)  & 1.396 & 0.905 & 0.913 & \textbf{0.899} \\
\bottomrule
\end{tabular*}
}
\end{table*}

\subsection{Leaker Classification}
Given the sensitivity of the regression models to choices of subgrid modeling, we instead consider whether it is possible to simply classify galaxies as leakers or non-leakers. We construct classification models of all four wavelength ranges according to the methodologies outlined in Section~\ref{sec:ML Methods}, and present the pooled-variant confusion matrices and classification performance metrics in Table \ref{tab:pooled_classification_performance}. When all MEGATRON variants are included in the train and test sets, the four classifiers correctly identify $\sim93.6-95.3\%$ of non-leakers and $\sim94.2-96.3\%$ of leakers. This result is indeed very promising. We note that non-leakers far outnumber LyC leakers in the MEGATRON simulations. Nevertheless, even considering the false positives, independent of wavelength range, $\sim2/3$ of galaxies that would be identified as leakers are actually leakers. Moreover, the classifiers are very complete in that very few true leakers are falsely classified as non-leakers. As above, the question is whether these classification results generalize.

Table~\ref{tab:classification_generalization} shows that when we leave one MEGATRON physics variant out of the train set and test our models on galaxies of that physics variant, balanced accuracies drop, as expected, but remain quite high and in the range $\sim0.8-0.95$. Contrary to the regression models, model performance is least affected when Efficient SF or Bursty SF are excluded and most affected when High $\epsilon_\mathrm{ff}$, HN or Variable IMF are excluded. Our results indicate that it is possible to develop classifiers that are relatively insensitive to subgrid modeling choices. This direction thus represents a promising avenue for interpreting real spectroscopic datasets.

\begin{table*}[t]
\tabletypesize{\footnotesize}
\setlength{\manuscripttablewidth}{\linewidth}
\centering
\caption{Performance of the pooled-variant Extra Trees classifiers evaluated using stratified five-fold cross-validation. Leakers are defined as galaxies with \(f_{\mathrm{esc}}\geq0.1\), while non-leakers have \(f_{\mathrm{esc}}<0.1\). The primary performance metric adopted is balanced accuracy (BA). TP and TN respectively denote true positive and true negative. FP and FN respectively denote false positive and false negative. The rows of the confusion matrices correspond to true classes while the columns correspond to predicted classes.}
\label{tab:pooled_classification_performance}

{\footnotesize
\renewcommand{\arraystretch}{1.15}
\setlength{\tabcolsep}{2.5pt}
\begin{tabular*}{\manuscripttablewidth}{@{\extracolsep{\fill}}lcccccrrrr@{}}
\toprule
& \multicolumn{5}{c}{Classification performance}
& \multicolumn{4}{c}{OOF confusion-matrix counts} \\
\cmidrule(lr){2-6}
\cmidrule(lr){7-10}
Wavelength
& \shortstack{Mean fold\\BA}
& \shortstack{OOF\\BA}
& \shortstack{OOF\\accuracy}
& \shortstack{Non-leaker\\recall}
& \shortstack{Leaker\\recall}
& TN
& FP
& FN
& TP \\
\midrule
UV      & \(0.939 \pm 0.003\) & 0.939 & 0.937 & 0.936 & 0.942 & 136363 & 9293 & 836 & 13663 \\
Optical & \(0.953 \pm 0.003\) & 0.953 & 0.950 & 0.949 & 0.956 & 138365 & 7374 & 637 & 13831 \\
Mid-IR  & \(0.956 \pm 0.001\) & 0.956 & 0.952 & 0.951 & 0.961 & 138577 & 7151 & 562 & 13924 \\
Far-IR  & \(0.958 \pm 0.002\) & 0.958 & 0.954 & 0.953 & 0.963 & 138794 & 6878 & 542 & 13956 \\
\bottomrule
\end{tabular*}
}

\medskip

\end{table*}

\begin{table*}[t]
\tabletypesize{\small}
\setlength{\manuscripttablewidth}{\linewidth}
\centering
\caption{Comparison of the performance of pooled-variant and leave-one-out Extra Trees classifiers. The primary performance metric adopted is balanced accuracy (BA). Leakers are defined as galaxies with \(f_{\mathrm{esc}}\geq0.1\), while non-leakers have \(f_{\mathrm{esc}}<0.1\). Bold values indicate the highest balanced accuracy within each evaluation sample.}
\label{tab:classification_generalization}
{\small
\renewcommand{\arraystretch}{1.15}
\begin{tabular*}{\manuscripttablewidth}{@{\extracolsep{\fill}}lcccc@{}}
\toprule
Evaluation sample & UV & Optical & Mid-IR & Far-IR \\
\midrule
Pooled five-fold OOF & 0.939 & 0.953 & 0.956 & \textbf{0.958} \\
High $\epsilon_\mathrm{ff}$, HN held out & 0.837 & 0.871 & \textbf{0.883} & 0.850 \\
Variable IMF held out & 0.893 & 0.886 & \textbf{0.894} & 0.800 \\
Bursty SF held out & 0.934 & 0.952 & 0.952 & \textbf{0.953} \\
Efficient SF held out & 0.940 & 0.936 & \textbf{0.948} & 0.947 \\
\bottomrule
\end{tabular*}
}
\end{table*}

\section{Observational Application}
\subsection{Application to DESI}
\label{sec:Observation App}
Having shown that we can develop classifiers for LyC leakage that are relatively insensitive to subgrid modeling choices in the MEGATRON simulation, we now apply the optical wavelength classification models to star-forming galaxies in DESI DR1 \citep{2025arXiv250314745D}. We use emission line measurements from the FastSpecFit value-added catalog \citep{2023ascl.soft08005M} for the SV3-bright time program. The parent catalog contains $\sim265,000$ objects, and we apply numerous cuts. We limit our selection to only galaxies with secure redshifts within the range $0.01 < z < 0.45$. This specified redshift range ensures that all emission lines used in the optical model remain within the coverage of DESI. We require SPECTYPE = GALAXY.  We also require the signal-to-noise ratio to be greater than 5 for H$\alpha$, H$\beta$, and [O~{\small III}]~$\lambda$5007 and greater than 10 for [O~{\small II}]~$\lambda$3727 and [O~{\small II}]~$\lambda$3729. These signal-to-noise cuts were made because these are the only emission lines in the optical wavelength used in our subsequent classification model. The signal-to-noise ratio for [O~{\small II}]~$\lambda$3727 and [O~{\small II}]~$\lambda$3729 is set higher because [O~{\small II}]~$\lambda3729/$[O~{\small II}]~$\lambda3727$ later accounts for $>50\%$ of the feature importance of the model. We note that these cuts bias our sample towards galaxies with stronger emission lines, and they tend to be galaxies that are more star forming. Lastly, we remove contamination from AGNs by limiting our selection to galaxies that are classified as star-forming by the criterion in \cite{2003MNRAS.346.1055K}. After applying the cuts, 19281 galaxies remain in our sample, with median redshift $z=0.17$. For context, $90\,\%$ of the galaxies remaining in the DESI sample have a stellar mass within the range of $8.94<\log_{10}(M_\star/M_\odot)<10.05$, whereas the vast majority of MEGATRON simulated galaxies have $\log_{10}(M_\star/M_\odot)<8$. The mismatch is undoubtedly significant, and we acknowledge that the difference in structure and feedback in galaxies of different sizes may affect the performance of our models. However, the primary consideration when applying tree-based models is feature-space coverage, and stellar mass is not a feature that is inputted into our model. Furthermore, the performance of our classifiers remains near constant across the mass and luminosity ranges of our MEGATRON training set.  

The mock spectra of MEGATRON simulated galaxies are all dust-free \citep{katz2025megatronreproducingdiversityhighredshift}, whilst FastSpecFit only provides observed fluxes and rest-frame equivalent widths. To account for observational effects on spectra, we apply dust corrections to the emission lines supplied by FastSpecFit. We use an E(B-V) value derived from the observed H$\alpha$/H$\beta$ ratio whilst assuming an intrinsic Case B value of 2.86 as well as the \cite{1989ApJ...345..245C} extinction law. We convert corrected flux values to luminosities and directly use the supplied equivalent widths.

\begin{figure}
    \centering
    \includegraphics[width=\linewidth,height=0.78\textheight,keepaspectratio]{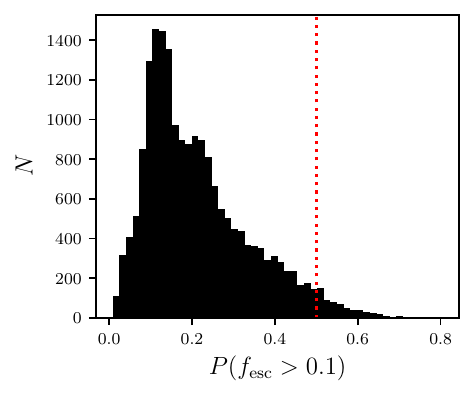}
        \caption{Histogram of leaker probabilities of DESI galaxies in our selected sample. Leakers are defined as galaxies with $f_\mathrm{esc}\geq0.1$. A red-dotted line separates galaxies predicted with greater than and less than a $50\,\%$ chance of being leakers. $\lesssim 3 \%$ of galaxies in the sample are classified as leakers.}
    \label{fig:DESI_Histogram}          
\end{figure}

DESI supplies data for constructing eight out of the ten features (listed in Table~\ref{tab:selected_regression_features}) utilized in our original optical models. This includes [O~{\small II}] $\lambda3729/\lambda3726$, [S~{\small II}] $\lambda6716/\lambda6731$, H$\alpha$ and H$\beta$ equivalent widths, O32, [O~{\small I}] $\lambda6300$, [S~{\small II}] $\lambda6716$, and $\lambda6731$. However, because [S~{\small II}] and [O~{\small I}] luminosities of most objects in DESI are significantly stronger than the MEGATRON simulated galaxies, we exclude these features from our models to prevent extrapolation. After doing so, four features remain: [O~{\small II}] $\lambda3729/\lambda3726$, H$\alpha$ and H$\beta$ equivalent widths, and O32. We then construct a classification model using these four features applying the methodology outlined in Section~\ref{sec:ML Methods} and present a histogram of leaker probabilities in Figure~\ref{fig:DESI_Histogram}. We also present a comparison of balanced accuracies for the ten-feature optical classifier and four-feature optical classifier in Table~\ref{tab:classification_generalization_4feature}. We find that $\sim3\,\%$ of DESI galaxies in our star-forming sample are predicted to have LyC escape fractions $>10\,\%$. LyC leakage is thus rare. Accounting for the fact that only $2/3$ of leakers predicted by our model are true leakers, the true leaking fraction may be $<2\%$ of star-forming galaxies.

\begin{table}[t]
\tabletypesize{\footnotesize}
\setlength{\manuscripttablewidth}{\linewidth}
\centering
\caption{Comparison of the performance of the full ten-feature optical and the DESI-applicable four-feature optical Extra Trees classifiers across the pooled-variant and leave-one-out models. The four features used for the DESI-applicable model are [O\,\textsc{ii}]\,$\lambda3729/\lambda3726$, EW(H$\beta$), EW(H$\alpha$), and O32. The primary performance metric adopted is balanced accuracy (BA). Leakers are defined as galaxies with \(f_{\mathrm{esc}}\geq0.1\), while non-leakers have \(f_{\mathrm{esc}}<0.1\). Bold values indicate the highest balanced accuracy within each evaluation sample.}

\label{tab:classification_generalization_4feature}
{\footnotesize
\renewcommand{\arraystretch}{1.15}
\setlength{\tabcolsep}{3pt}
\begin{tabular*}{\manuscripttablewidth}{@{\extracolsep{\fill}}>{\raggedright\arraybackslash}p{0.52\manuscripttablewidth}cc@{}}
\toprule
Evaluation sample & \shortstack{10\\feature} & \shortstack{4\\feature} \\
\midrule
Pooled five-fold OOF & \textbf{0.953} & 0.919 \\
High $\epsilon_\mathrm{ff}$, HN held out & \textbf{0.871} & 0.821 \\
Variable IMF held out & \textbf{0.886} & 0.784 \\
Bursty SF held out & \textbf{0.952} & 0.923 \\
Efficient SF held out & 0.936 & \textbf{0.948} \\
\bottomrule
\end{tabular*}
}
\end{table}

\subsection{Properties of Identified Leakers}
\label{sec:leaker_property_results}
\begin{figure*}
    \centering
    \includegraphics[width=\linewidth,height=0.78\textheight,keepaspectratio]{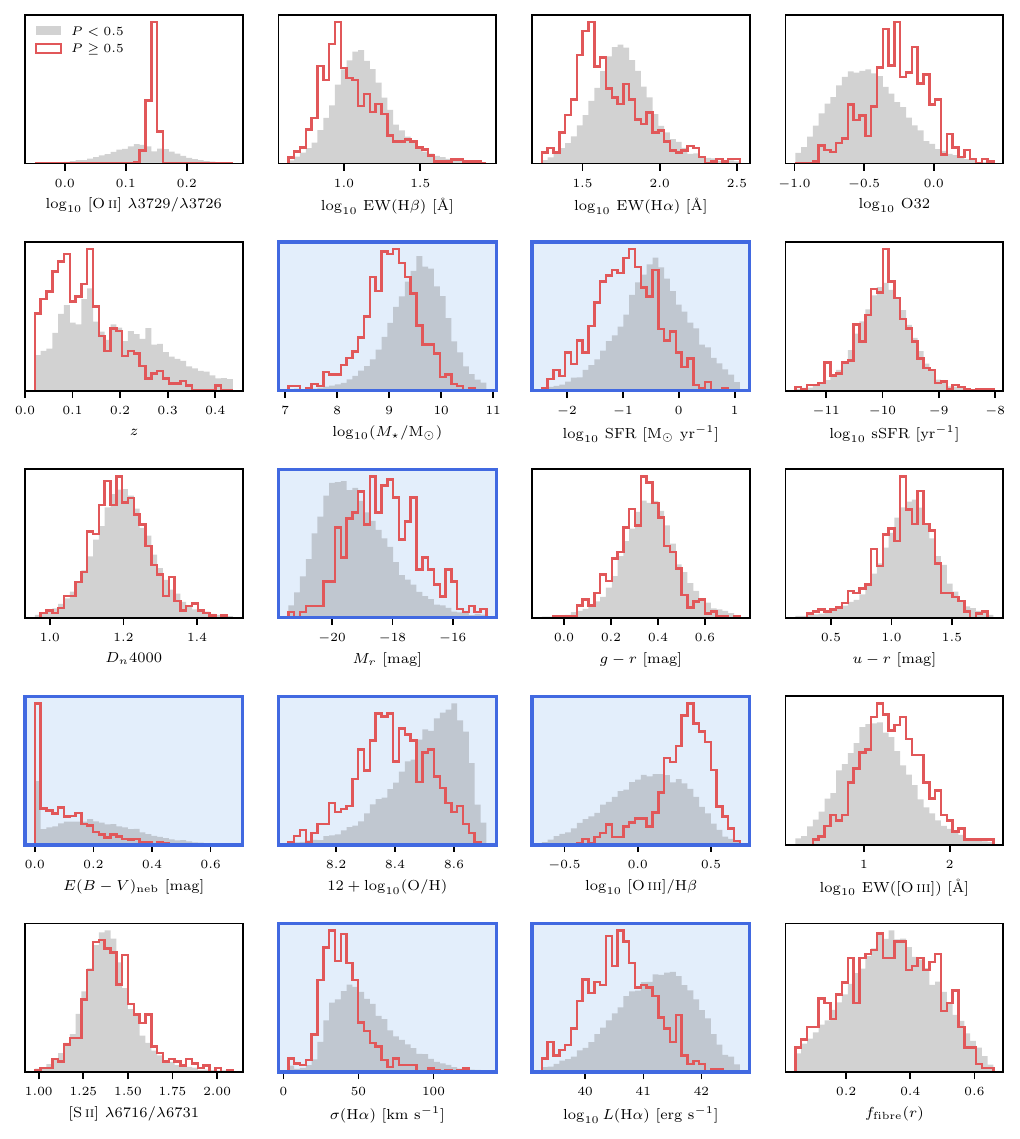}
        \caption{Comparison of the distribution of galaxy properties between classified non-leakers and leakers within the DESI survey. We show PDFs of twenty galaxy properties. $D_n4000$ denotes the narrow 4000 \angstrom~break index \citep{1999ApJ...527...54B}, $E(B-V)_\mathrm{neb}$ denotes the nebular color excess, and $f_\mathrm{fibre}(r)$ denotes the fraction of the total $r$-band light of a galaxy that lies within the 1.5''-diameter DESI fibre. The red hollow histograms indicate the PDF of the subset of DESI galaxies identified as leakers, and the gray solid histograms indicate the PDF of the subset of DESI galaxies identified as non-leakers. Leakers are defined as galaxies with $f_\mathrm{esc}\geq0.1$. The set of galaxy properties includes those used in our classification model and a selected sample not used in our model. The panels showing the most prominent distinguishing features of identified leakers are colored in blue. These features are determined by eye and confirmed by applying a Kolmogorov-Smirnov (KS) test \citep{Kolmogorov1933,Smirnov1948} and selecting the eight features with the highest $D$ values. We highlight that compared to candidate non-leakers, candidate leakers within the DESI sample typically have lower mass, dust attenuation, and metallicity.}
    \label{fig:DESI_leaker_properties}          
\end{figure*}

\begin{figure*}
    \centering
    \includegraphics[width=\linewidth,height=0.78\textheight,keepaspectratio]{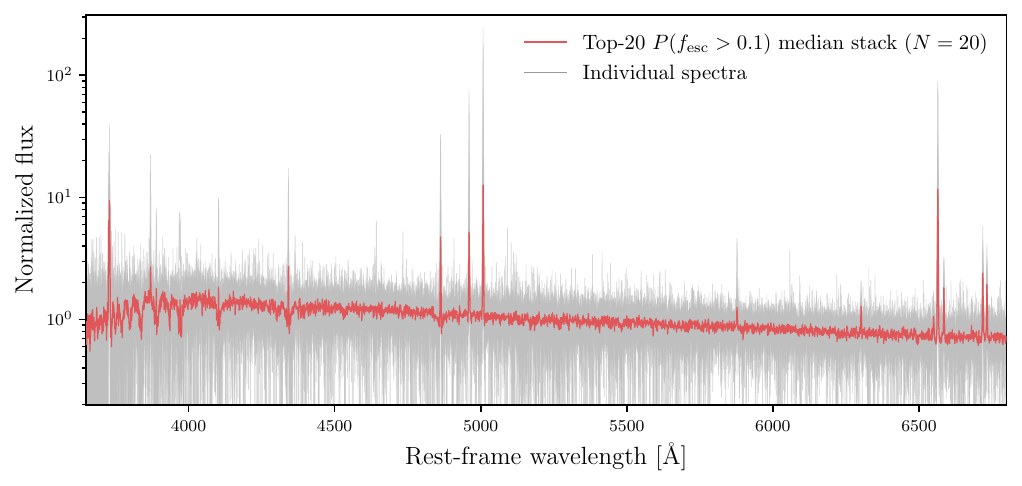}
        \caption{Comparison of the stacked spectra of all individual galaxies (gray) in the DESI sample to the median stacked spectra of the classifier-determined 20 most likely leakers (red). Leakers are defined as galaxies with $f_\mathrm{esc}\geq0.1$. }
    \label{fig:DESI_stacks}          
\end{figure*}

\begin{figure*}
    \centering
    \includegraphics[width=\linewidth,height=0.78\textheight,keepaspectratio]{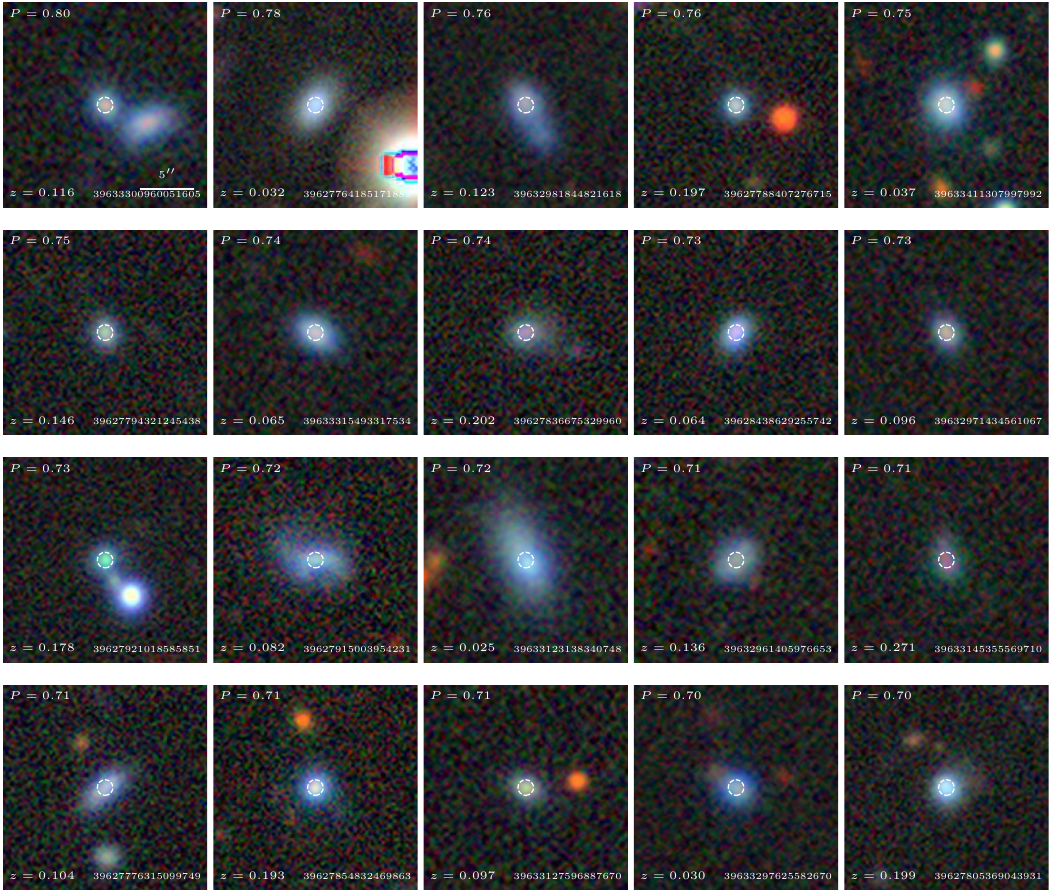}
        \caption{A collection of 20 cutouts of DESI galaxies identified with the highest probability of being leakers. Leakers are defined as galaxies with $f_\mathrm{esc}\geq0.1$. The redshifts and classifier-determined leaker probabilities of each galaxy are annotated in each panel. The DESI TARGETIDs of the galaxies are annotated in the bottom right of each panel. For the RGB images, red is mapped to z-band, green is mapped to r-band, and blue is mapped to g-band.}
    \label{fig:DESI_stamps}          
\end{figure*}

It is interesting to explore whether the galaxies identified as LyC leakers have any distinguishing characteristics compared to the full DESI sample. In Figure~\ref{fig:DESI_leaker_properties} we compare probability distribution functions of various galaxy and spectral properties for the leaker and non-leaker samples. First, we note that the identified leakers have $\log [\mathrm{O}~\mathrm{II}]~\lambda3729/\lambda3726$ narrowly scattered within $\sim0.05$ dex while the other galaxies have $\log [\mathrm{O}~\mathrm{II}]~\lambda3729/\lambda3726$ spread across $\sim0.2$ dex. The strong discrepancy between the two distributions of $\log [\mathrm{O}~\mathrm{II}]~\lambda3729/\lambda3726$ likely derives from the [O~{\small II}] density diagnostic accounting for $>50\%$ of the feature importance of our classifier model. In other words, leaker classification is strongly decided by the $\log [\mathrm{O}~\mathrm{II}]~\lambda3729/\lambda3726$ value of a galaxy. We further note that our model appears to consider weak nebular equivalent widths as a feature of leakers, as seen in their comparatively low EW(H$\alpha$) and EW(H$\beta$) distributions. If radiation is leaking from the ISM, the EW of recombination lines is expected to decrease as the ionizing photons are not absorbed and re-emitted into the optical. Of the galaxy properties not used as model inputs, we see that leakers are typically identified as galaxies at lower redshift ($\sim0.12$ vs $\sim0.18$), with lower stellar mass ($\sim10^{9.0}$ vs $\sim10^{9.7}~\mathrm{M}_\odot$), fainter r-band magnitude $M_r$ ($\sim-18$ vs $\sim-19$), significantly less dust ($\sim0.1$ vs. $\sim0.2$ color excess $\rm E(B-V)$), lower gas phase metallicity ($\sim 8.4$ vs. $\sim 8.5$), higher $\log_{10}$[O~{\small III}]/H$\beta$ ($\sim$0.4 vs. $\sim$0.1 dex), higher $\log_{10}$EW([O~{\small III}]), narrower H$\alpha$ ($\sim$40 vs. $\sim$50 km/s), and weaker H$\alpha$ luminosity ($\sim40.8$ vs $\sim41.6$ dex). In summary, the identified potential leakers are primarily low-mass, high-ionization, dust- and metal-poor dwarfs. In Figure \ref{fig:DESI_stacks}, we plot the median stacked spectra of the top 20 most likely leakers and compare them to the individual spectra of all the DESI galaxies in the sample. We identify the leakers to emit strong [O~{III}] and [Ne~{III}] along with weak [N~{II}] and [S~{II}], line features that remain consistent with the low-mass, high-ionization, metal-poor archetype we identified. In Figure~\ref{fig:DESI_stamps}, we show 20 DESI galaxies identified by our classifier to have a $\geq70\,\%$ chance of being a leaker. We see that all of the suspected leakers look like compact blue dwarfs and note that some appear to be undergoing mergers. 
    
\section{Discussion}
\label{sec:discussion}
In this section, we discuss the physical implications of the results found in Section~\ref{sec:results}. In addition, we compare our models with others in the literature.

\subsection{Information Encoded by Nebular Diagnostics}
In the previous Section, we found that density and ionization parameter diagnostics were consistently selected as the most important feature for every wavelength range. The other density and ionization parameter diagnostics also generally rank highly relative to raw observables. The repeated high feature importance of the diagnostics across wavelength ranges suggests that the physical state of ionized gas contains important information relevant to $f_\mathrm{esc}$. Figure~\ref{fig:density_features} further reinforces this conclusion, as inferred electron densities exhibit clear anti-correlation with $f_\mathrm{esc}$ that is robust to subgrid modeling prescriptions. Importantly, the inferred electron densities using the [O~{\small II}]~3728/3726, [S~{\small III}]~33/18, and [O~{\small III}]~88/52 diagnostics are also robust to subgrid modeling assumptions. However, we note that directly selecting features based on feature importance does have drawbacks. Most notably, because our features are not orthogonal, feature importance may be divided between multiple correlated features despite them encoding the same physical information. As a result, we cannot cleanly conclude that higher feature importance equates to more encoded physical information, though we still expect it to be generally the case.

Within our simulations, low densities in ionized gas may indicate that stellar feedback has disrupted dense star-forming clouds or created channels that ionizing photons can escape through. Radiation-hydrodynamics simulations have shown that supernova feedback, by destroying stellar birth clouds and clearing sight lines in surrounding gas, can produce a delay between bursts of star formation and increased $f_\mathrm{esc}$  \citep{2014ApJ...788..121K,Trebitsch_2017,choustikov2026anatomylycescapemegatron}. Hence, although density diagnostics do not directly infer properties of the neutral gas regulating LyC escape, they may measure properties of ionized gas that are correlated with LyC leakage.

The high feature importance of ionization parameter diagnostics can be explained by closely related physics. High-ionization ratios such as O32 have long been proposed as evidence of density-bounded H~II regions with truncated low-ionization zones, which in turn allows for more ionizing photons to escape \citep{2013ApJ...766...91J,Nakajima_2014}. However, high ionization parameters or low metallicities can produce high O32 values without there necessarily being high $f_\mathrm{esc}$. In the context of the high redshift universe, high electron densities can bias O32 toward higher values \citep{2025ApJ...995..204M}. Indeed, Figure~\ref{fig:all_feature_comparison} and observational studies find substantial scatter between O32 and $f_\mathrm{esc}$, which ultimately suggests that high O32 is favorable for high $f_\mathrm{esc}$, but not robustly predictive of it \citep{2019MNRAS.483.5223B,2020MNRAS.498..164K,2020ApJ...902L..39B,choustikov2024physicsindirectestimatorslyman}. Thus, one should interpret the high feature importance assigned to ionization parameter diagnostics as suggestive of them encoding details of the ISM state rather than being individually strong predictors of $f_\mathrm{esc}$. 

It is important to make these distinctions because LyC absorption is primarily dictated by the column density and covering fraction of neutral hydrogen, not line-emitting ionized hydrogen. Indeed, observational studies have demonstrated that ionizing photons escape efficiently through optically thin holes or low-column-density channels in spatially non-uniform neutral media, and dust decreases the number of photons that can escape \citep{2018A&A...616A..29G,2018A&A...616A..30C,2022A&A...663A..59S}. When we measure low densities in the ionized gas using density diagnostics, that does not automatically equate to low column densities in neutral hydrogen. Instead, the diagnostics for ionized gas may be tracing the feedback history and ISM geometries that help produce sight lines conducive to LyC leakage. 

Finally, we note that the inferred densities are themselves subject to uncertainty, being highly sensitive to the calibration assumptions. This includes sensitivity to temperature, metallicity, ionization parameter, density structure, turbulence, among many other factors \citep{2017ApJ...849..132G,2019ARA&A..57..511K,2022ApJ...934L...8J,Xing_2026}. This uncertainty in inferred densities may be a major contributor to the scatter seen in Figure~\ref{fig:density_features}.

\subsection{Physics Dependence}
Although our regression models achieve $R^2\approx0.72-0.78$ when trained on a sample consisting of all MEGATRON variants, this does not imply that the patterns learned by the models are independent of simulation physics. In the all-variant experiment, both the train and test sets are drawn from the same sample of galaxies. Therefore, the model, when tested, is to some extent interpolating within a familiar distribution. In contrast, in the leave-one-out experiment, the test set galaxies are drawn from a model with different simulation physics, rendering the experiment an actual test of whether the learned links between spectra and $f_\mathrm{esc}$ remain independent of physical assumptions that distinguish various MEGATRON simulations.

Hence, the noticeably increased RMSE values of the leave-one-out experiment demonstrate that the learned patterns are substantially dependent on the physical assumptions of the MEGATRON models. This complicates the applicability of our models to actual observations, as we do not know to what extent real galaxies resemble each MEGATRON variant.  

It is also worth remembering that the increase in RMSE varies significantly depending on the variant that is excluded. These differences likely reflect the varying degrees of physical similarity and distributions of $f_\mathrm{esc}$ among the MEGATRON variants. Variable IMF, as mentioned in our regression and classification experiments, affects model performance the most when excluded. This is likely due to it changing the radiation source itself (Starburst99 vs BPASS). By varying the IMF, the abundance of massive stars can change significantly. As a result, the abundance of ionizing photons, continuum emission, and rate of chemical enrichment are all affected. This alters almost every spectroscopic feature we use for our models, and makes Variable IMF the most differentiated variant among the four variants for the purpose of predicting $f_\mathrm{esc}$.

Bursty SF and Efficient SF share most physics assumptions, including but not limited to the same initial conditions, stellar IMF, stellar population model, and turbulence-dependent star formation prescription \citep{katz2025megatronreproducingdiversityhighredshift}. The main difference between the two variants lies in the $5\times$ stronger supernova energy within the Bursty SF model that causes star formation to be more bursty. \cite{choustikov2026anatomylycescapemegatron} has recently shown that the Bursty feedback results in more efficient LyC leakage. Since a fundamentally different stellar population model and environment are not involved, one might expect most spectral features to remain reasonably unaffected and for either model to act as a suitable counterpart when the other variant can act as a suitable counterpart. However, this is not what we observed. Although excluding Bursty SF only led to a marginal increase in RMSE ($<0.07$ dex across models of all four wavelengths), excluding Efficient SF caused RMSE values to increase by $\sim0.17$ dex for the optical, mid-infrared, and far-infrared models and $0.5$ dex for the UV model. We argue that this discrepancy is caused by the relative lack of low $f_\mathrm{esc}$ coverage by High $\epsilon_\mathrm{ff}$, HN, Variable IMF, and Bursty SF. This forces the Efficient SF held out models to extrapolate when tested on Efficient SF galaxies, ultimately resulting in poor model performance.

High $\epsilon_\mathrm{ff}$, HN, by relaxing the Jeans criterion and fixing the efficiency per free fall time at 100\%, allows stars to form in lower density gas. As a result, the distribution of line-emitting gas and corresponding emission-weighted electron densities becomes significantly lowered. Since density diagnostics consistently hold the highest feature importance within our models, one might expect RMSE values to increase significantly. However, we instead observe RMSE values to remain relatively stable, increasing by $<0.005$~dex for the optical and far-infrared models and decreasing for the UV and mid-infrared models. Although $R^2$ values decrease substantially (by $>0.2$) across models of all four wavelength ranges, this is more of a reflection of the narrow range in $\log_{10}(f_\mathrm{esc})$. Ultimately, the lack of performance degradation suggests that the learned relations by the regression models seem to be robust to the subgrid prescriptions that distinguish High $\epsilon_\mathrm{ff}$, HN.

The leave-one-out experiment demonstrates that the applicability of our models to observations may be limited due to the extent to which differences in numerous underlying physical assumptions affect model performance. In other words, in order for a simulation-derived model to make robust predictions of $f_\mathrm{esc}$ for observations, the model should perform reasonably well across a broad range of plausible galaxy physics. 

\subsection{Classification as the More Robust Target}
$f_\mathrm{esc}$ is a quantity that is sensitive to the detailed properties of the ISM in galaxies and varies over many orders of magnitude. As such, the task of determining an exact value of $f_\mathrm{esc}$ via regression is physically plausible only to a certain extent. We have shown that almost every diagnostic exhibits significant scatter, including the multivariate models with high $R^2$. Moreover, for the MEGATRON simulations, we have not been able to construct models that robustly predict $f_\mathrm{esc}$ in a way that does not depend on the physics differences between the simulations. We note that in the relevant literature, different multivariate models have also been shown to produce estimates of $f_\mathrm{esc}$ that differ substantially \citep{jaskot2024multivariatepredictorslycescapeb,2025ARA&A..63...45J}.

By pivoting to classification, we undoubtedly lose out on information about the precise value of $f_\mathrm{esc}$. However, the regression generalization experiment demonstrates that much of this information cannot be predicted robustly. Nevertheless, we find that classification models can be accurate for consistently distinguishing galaxies with $f_\mathrm{esc}$ greater or lower than the threshold of $f_\mathrm{esc}=0.1$. Given the high variance inherent in $f_\mathrm{esc}$, perhaps classification is the more well-motivated exercise. Classification is still not completely independent of assumed physics; however, in our leave-one-out experiments, we find that classification is significantly more robust than regression, and achieves accuracies $>80\%$. Hence we argue that classification performs well enough to be applied to real data.

The robustness of classification relative to regression may also have further implications. On a fundamental level, regression and classification models summarize the same conditional distribution, $p(f_{\rm esc} \mid \mathbf{x})$, where $\mathbf{x}$ denotes the vector of input observables supplied to the models. The difference arises from the fact that regression estimates the
conditional mean of $\log_{10} f_{\rm esc}$,
\begin{equation}
    \mathbb{E}\!\left[\log_{10} f_{\rm esc} \mid \mathbf{x}\right]
    = \int_{0}^{1} \log_{10} f_{\rm esc}\,
    p(f_{\rm esc} \mid \mathbf{x})\, \mathrm{d}f_{\rm esc},
\end{equation}
whereas the classifier estimates the probability mass above the threshold,
\begin{equation}
    P(f_{\rm esc} \geq 0.1 \mid \mathbf{x})
    = \int_{0.1}^{1} p(f_{\rm esc} \mid \mathbf{x})\,
    \mathrm{d}f_{\rm esc}.
\end{equation}
When $p(f_{\rm esc} \mid \mathbf{x})$ is broad or bimodal, the efficacy of regression may deteriorate as a result of the conditional mean yielding a poor summary of the distribution. However, at the same time, classification may still provide accurate results because it broadly considers whether $P(f_{\rm esc} \geq 0.1 \mid \mathbf{x})\geq0.5$. 

At last, we note that although our threshold of $f_\mathrm{esc}=0.1$ is useful in roughly gauging whether galaxies are high LyC leakers, the threshold is not unique. Future work should test how sensitive classification results are to different thresholds and whether there is an alternative threshold that is more physically grounded.

\subsection{Application to DESI Data}
In Section~\ref{sec:Observation App}, we applied a four-feature classification model to a sample of galaxy spectra from DESI. The classifier identified $\sim 3\,\%$ of the sample as leakers, suggesting that they possess optical features similar to simulated MEGATRON leakers. However, because of the absence of direct $f_\mathrm{esc}$ measurements of DESI galaxies, these galaxies cannot be confirmed to be leakers.

Nevertheless, we show that candidate leakers tend to have lower mass, dust attenuation, and metallicity. These general trends resemble properties associated with strong LyC leakers in LzLCS \citep{Flury_2022} and a number of simulation studies \citep[e.g.][]{Ma_2020,Rosdahl_2022}. For instance, observations have associated strong LyC leakage with low UV attenuation \citep{2022A&A...663A..59S}. As such, the identified galaxies are plausible candidates for follow-up study.

Figure~\ref{fig:DESI_stamps} shows that the identified leakers typically exhibit a compact, blue appearance. However, this does not indicate that bluer galaxies are preferentially selected as leakers. As seen in Figure~\ref{fig:DESI_leaker_properties}, the g-r color distributions of leakers and non-leakers are effectively identical. The apparent blue appearance of identified leakers likely derives from the selection criteria of our DESI sample. Because of our strict signal-to-noise cuts for emission lines, the sample is biased towards bluer galaxies with stronger star formation.

\subsection{Caveats}
\subsubsection{Simulation Limitations}
Our models are constructed exclusively from the four MEGATRON physics variants. As such, we could only test the extent to which our regression and classification models generalize well across the various underlying physics assumptions of the four MEGATRON variants. However, the four MEGATRON variants do not encompass the complete range of plausible galaxy models, and so our models' ability to generalize to other simulations and observations is unknown and should be explored in future work. 

Particularly, we note that MEGATRON galaxies are typically low mass, UV-faint, and at high redshift ($z\sim8$) whereas galaxies in the DESI are at low redshift ($z\sim0$) and have higher masses. Thus, the observational application of our classification models to DESI implicitly assumes some consistency in relations between observables and $f_\mathrm{esc}$ across systems of a wide mass and redshift range.

\subsubsection{Observational Limitations}
When constructing mock spectra, MEGATRON does not include dust attenuation or RT effects. Because MEGATRON galaxies are low-mass systems expected to be fairly dust poor, the effects of neglecting dust should not be significant. However, depending on the observable in question, the effects of ignoring RT effects may be substantial. For example, because resonant scattering is not considered, all resonant line luminosities measured in MEGATRON are, in essence, an upper limit. Nevertheless, these effects should be partially mitigated as a result of our feature selection. For instance, the strong resonant scattering of Ly$\alpha$ in neutral hydrogen was a main point of consideration behind our choice to exclude the line from our models.

Additionally, mock observables produced by MEGATRON do not model realistic measurement uncertainties and other observational effects. These uncertainties can affect the reliability of line ratio values, especially if the emission lines are already weak. Nevertheless, these effects should be subdominant compared to uncertainties in galaxy formation physics. 

Lastly, the availability of different observables varies depending on observational instrumentation and galaxy redshift, so some of the parameters in our ten-parameter models may be unavailable depending on the galaxy catalog of choice. In general, this is not a significant concern. When observables of low feature importance within our models are excluded, model performance is broadly conserved. Therefore, as long as catalogs have high signal-to-noise measurements of the few features with the highest feature importance, our models should be applicable.

\section{Conclusions}
Simulation-based theoretical models have been used to develop indirect diagnostics for $f_\mathrm{esc}$, the fraction of galaxy-produced hydrogen-ionizing photons. However, it is unknown whether these models generalize well to subgrid prescriptions different from those they were calibrated on, which puts uncertainty on their applicability to observations. We have used mock galaxy spectra from four variants of the MEGATRON cosmological simulations to assess the extent to which the LyC $f_\mathrm{esc}$, the fraction of galaxy-produced hydrogen-ionizing photons that escape to the IGM, can be inferred accurately and in a manner robust to variations in subgrid physics. We constructed Extra Trees regression and classification models using observables in UV, optical, Mid-IR, and Far-IR wavelength ranges. We pay particular attention to nebular diagnostics, and investigate whether they outperform standard observables. Our main results and conclusions are as follows.
\\ \\
1. \textbf{Individual observables show significant scatter and physics dependence when used to infer $\boldsymbol{f_{\mathrm{esc}}}$.} Although select individual galaxy properties and observables such as $M_{\rm gas}$ exhibit correlation with $f_\mathrm{esc}$, large scatter and inconsistencies across different MEGATRON physics variants are likewise present.
\\ \\
2. \textbf{Electron density diagnostics are potential indicators for $f_\mathrm{esc}$.} Electron-density estimates obtained using the optical [O~{\small II}], mid-infrared [S~{\small III}], and far-infrared [O~{\small III}] electron-density diagnostics exhibit a clear anti-correlation with $f_\mathrm{esc}$ that is robust to subgrid physics, achieving $R^2$ values of $\sim0.5$. Additionally, electron density diagnostics are consistently selected as the most important features in multivariate regression models of $f_\mathrm{esc}$, while ionization parameters also exhibit high feature importance.
\\ \\
3. \textbf{Multivariate regression models of $f_\mathrm{esc}$ are not robust to subgrid modeling choices.} When the training and testing sets are selected from the combined pool of galaxies of all four MEGATRON physics variants, our multivariate regression models achieve $R^2=0.715-0.782$. However, when one physics variant of MEGATRON is left out of the training set and used for testing, model performance decreases dramatically (RMSE increases by up to 0.5 dex). Hence, the learned mapping between spectra and $f_\mathrm{esc}$ is highly sensitive to subgrid modeling.
\\ \\
4. \textbf{Binary classification of $f_\mathrm{esc}$ across the threshold of $f_\mathrm{esc}=0.1$ is more robust and less affected by underlying physics changes.} Pooled binary classification into leakers and non-leakers achieves balanced accuracies $\sim0.95$. When the leave-one-out experiment is repeated for classification, balanced accuracies still reach approximately 80--95$\,\%$.
\\ \\
5. \textbf{Applying our classification models to DESI data identifies low-mass, dust- and metal-poor dwarfs as candidates for strong LyC leakers}. A 4-feature classification model trained on MEGATRON data predicted $\sim3\%$ of galaxies in the selected sample of DESI to be leakers. Identified leakers typically have lower mass, dust attenuation, and metallicity compared to non-leakers.
\\ \\
In this work, we have provided a detailed examination of the dependence of simulation-based $f_\mathrm{esc}$ inference on subgrid prescriptions. We have highlighted the subgrid dependence of some $f_\mathrm{esc}$ diagnostics while also identifying numerous density diagnostics to be promising subgrid invariant indicators for $f_\mathrm{esc}$. More importantly, we have developed classification models that robustly constrain $f_\mathrm{esc}$ across all the subgrid prescriptions represented by MEGATRON. Nevertheless, future work will be required to understand subgrid dependencies of $f_\mathrm{esc}$ calibrations across a wider range of cosmological simulations.

\label{sec:conclusions}

\section*{Acknowledgments}

NC acknowledges support from the Kavli Institute for Cosmology, Cambridge and the Kavli Foundation. TK was supported by the National Research Foundation of Korea (RS-2022-NR070872 and RS-2025-00516961) and by the Yonsei Fellowship, funded by Lee Youn Jae. KM acknowledges financial support from the Flemish Fund for Scientific Research (FWO-Vlaanderen) through grant 12AJQ26N. FRM is supported by the Kavli Institute for Cosmological Physics at the University of Chicago through an endowment from the Kavli Foundation and its founder Fred Kavli. MPR acknowledges support from the UK Research and Innovation Science and Technology Facilities Council (STFC) grant UKRI/4103. RS is supported by a Career Development Research Fellowship at St John's College, Oxford, and by a Hintze Prize Fellowship in Cosmology at the Oxford Hintze Centre for Astrophysical Surveys, which is funded through generous support from the Hintze Family Charitable Foundation.

MEGATRON made extensive use of the dp016, dp265, dp373, and dp379 projects on the DiRAC ecosystem. This work was performed using the DiRAC Data Intensive service at Leicester, operated by the University of Leicester IT Services, which forms part of the STFC DiRAC HPC Facility (www.dirac.ac.uk). The equipment was funded by BEIS capital funding via STFC capital grants ST/K000373/1 and ST/R002363/1 and STFC DiRAC Operations grant ST/R001014/1. This work used the DiRAC@Durham facility managed by the Institute for Computational Cosmology on behalf of the STFC DiRAC HPC Facility (www.dirac.ac.uk). The equipment was funded by BEIS capital funding via STFC capital grants ST/P002293/1, ST/R002371/1 and ST/S002502/1, Durham University and STFC operations grant ST/R000832/1. This work was performed using resources provided by the Cambridge Service for Data Driven Discovery (CSD3) operated by the University of Cambridge Research Computing Service (www.csd3.cam.ac.uk), provided by Dell EMC and Intel using Tier-2 funding from the Engineering and Physical Sciences Research Council (capital grant EP/T022159/1), and DiRAC funding from the Science and Technology Facilities Council (www.dirac.ac.uk). DiRAC is part of the National e-Infrastructure. The authors thank Jonathan Patterson for smoothly running the Glamdring Cluster hosted by the University of Oxford, where part of the data processing was performed. The authors also acknowledge financial support from Oriel College’s Research Fund. The material in this manuscript is based upon work supported by NASA under award No. 80NSSC25K7009.

The authors thank Romain Teyssier and Leo Michel-Dansac for both developing and open-sourcing {\small RAMSES} and {\small RASCAS}, respectively. We thank the developers and maintainers of \textsc{pynbody} (\citealt{Pontzen2013}), \textsc{yt} (\citealt{Turk2011}), \textsc{NumPy} (\citealt{vanderWalt2011, Harris2020}), \textsc{SciPy} (\citealt{Virtanen2020}), \textsc{jupyter} (\citealt{Ragan-Kelley2014}), \textsc{matplotlib} (\citealt{Hunter2007}), \textsc{cmasher} (\citealt{van-der-Velden:2020}), \textsc{pandas} (\citealt{reback2020pandas,mckinney-proc-scipy-2010}), the Astrophysics Data Service, and the arXiv pre-print repository for providing open-source software and services that were used extensively in this work.

%\clearpage
%%%%%%%%%%%%%%%%%%%% REFERENCES %%%%%%%%%%%%%%%%%%

\bibliographystyle{mnras}
\bibliography{References}

\onecolumngrid
\clearpage
%%%%%%%%%%%%%%%%% APPENDICES %%%%%%%%%%%%%%%%%%%%%
\begin{appendix}
\section{Regression and Classification Full Outputs}
\label{sec:appendix}
Here we provide the full regression plots for the leave-one-out regression models and the full confusion matrices for the leave-one-out classifiers.

\begin{figure*}[!hbp]
    \centering

    \includegraphics[
        width=\textwidth,
        height=0.39\textheight,
        keepaspectratio
    ]{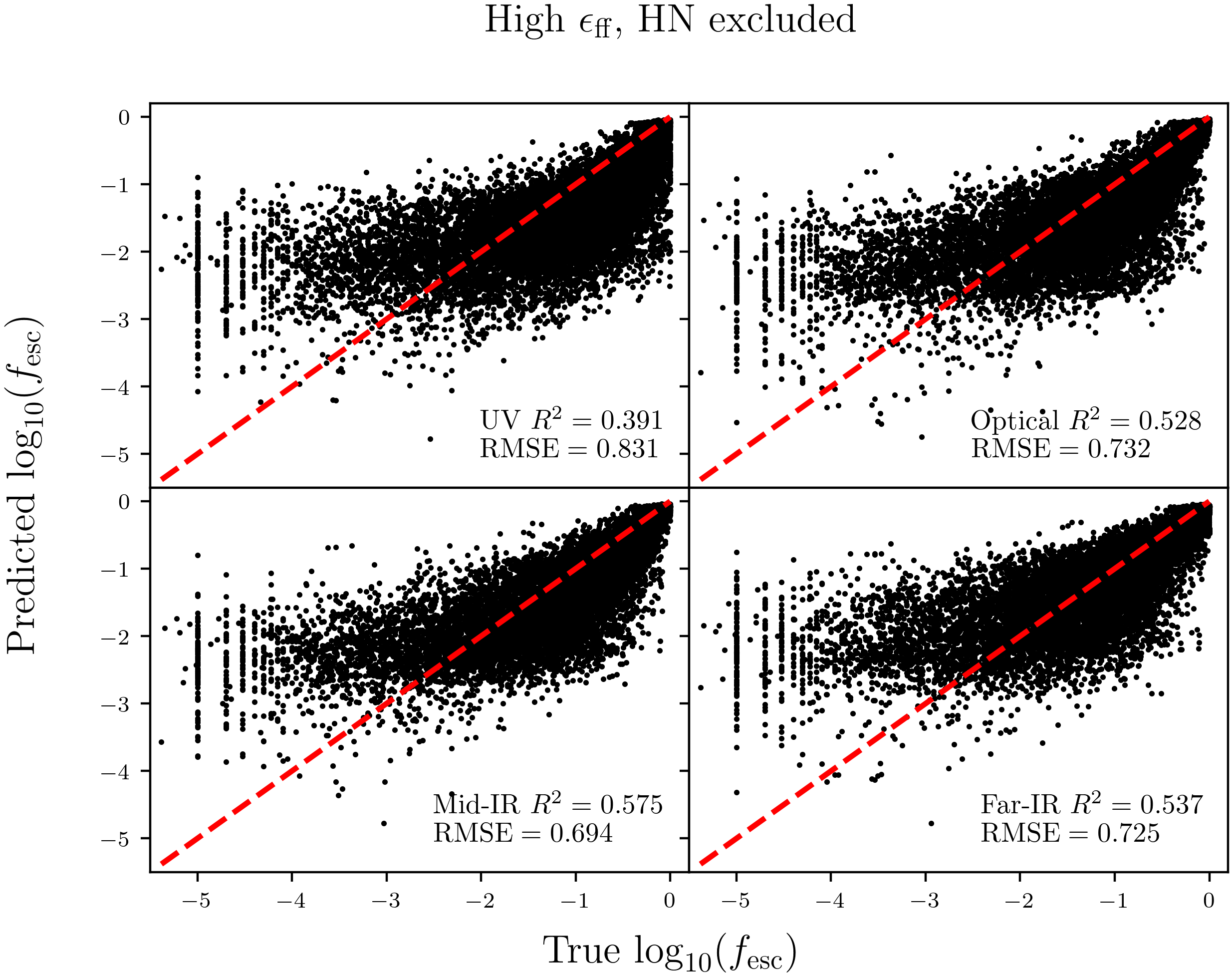}

    \vspace{0.5em}

    \includegraphics[
        width=\textwidth,
        height=0.39\textheight,
        keepaspectratio
    ]{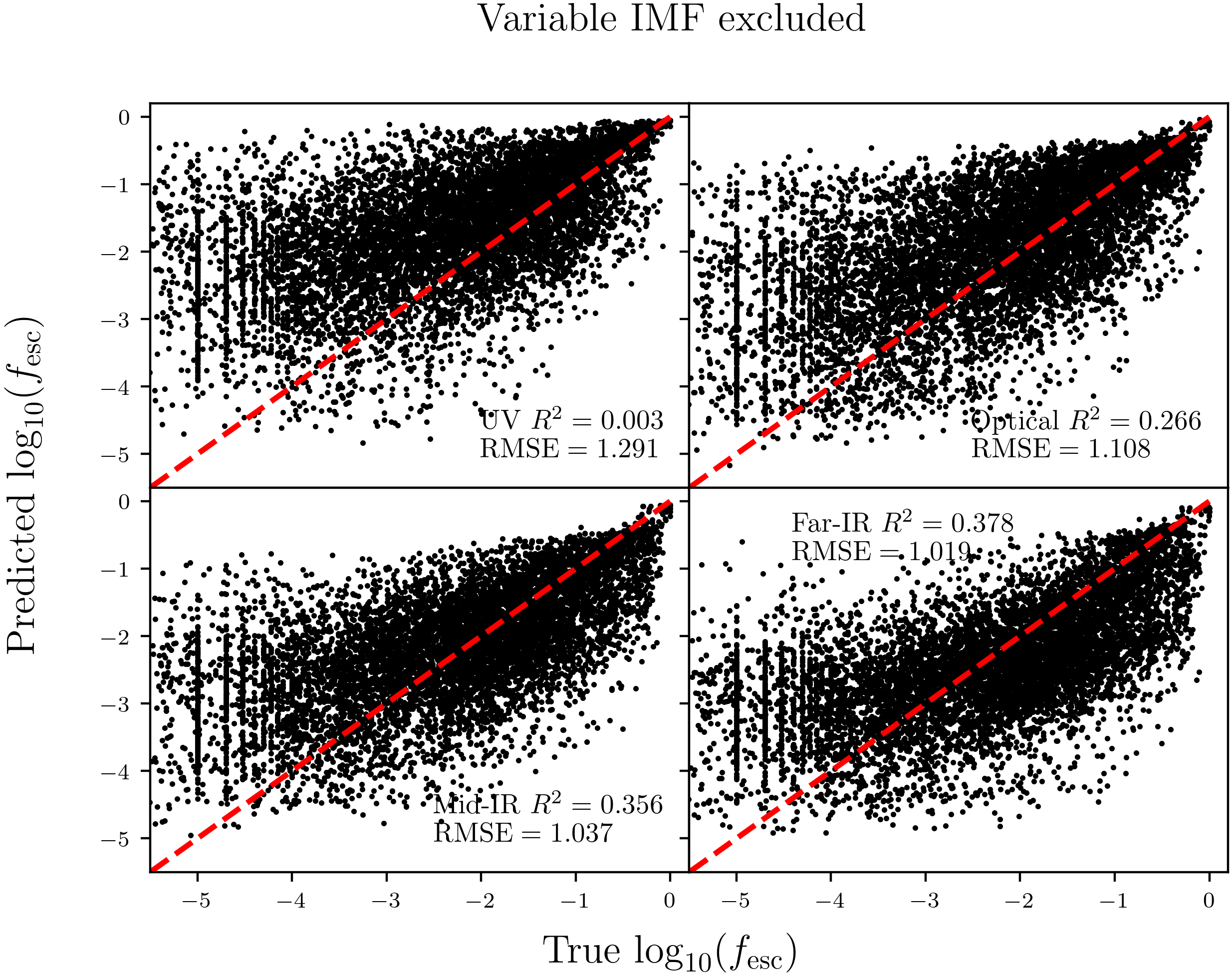}

    \caption{Comparison of true $\log_{10}(f_\mathrm{esc})$ and $\log_{10}(f_\mathrm{esc})$ predicted by leave-one-out Extra Trees regression models. We indicate one-to-one correlation using red dotted lines. $R^2$ and RMSE values for each model are computed and used as metrics for assessing model performance.}
    \label{fig:one_sim_exclude}
\end{figure*}

\begin{figure*}
    \ContinuedFloat
    \centering

    \includegraphics[
        width=\textwidth,
        height=0.39\textheight,
        keepaspectratio
    ]{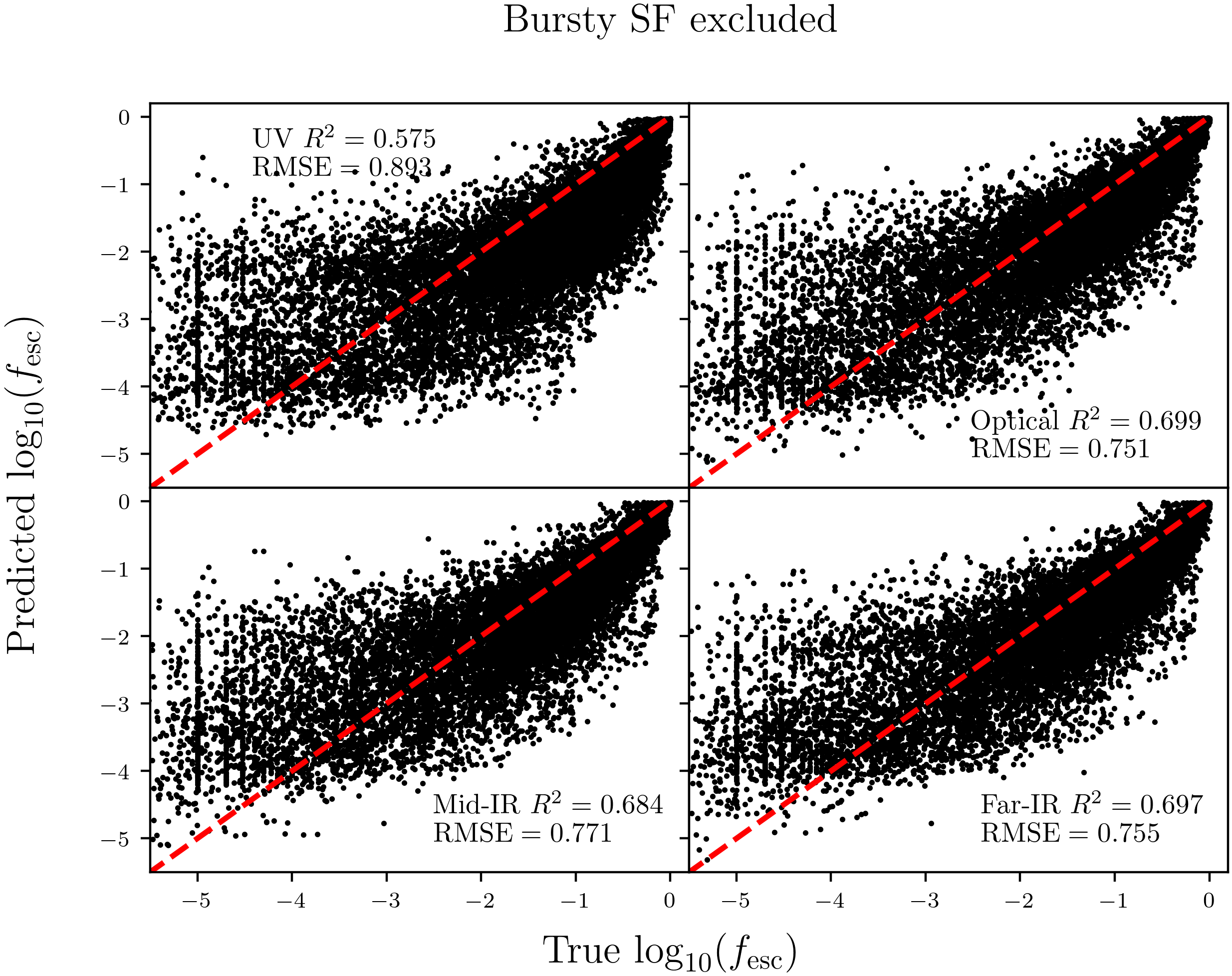}

    \vspace{0.5em}

    \includegraphics[
        width=\textwidth,
        height=0.39\textheight,
        keepaspectratio
    ]{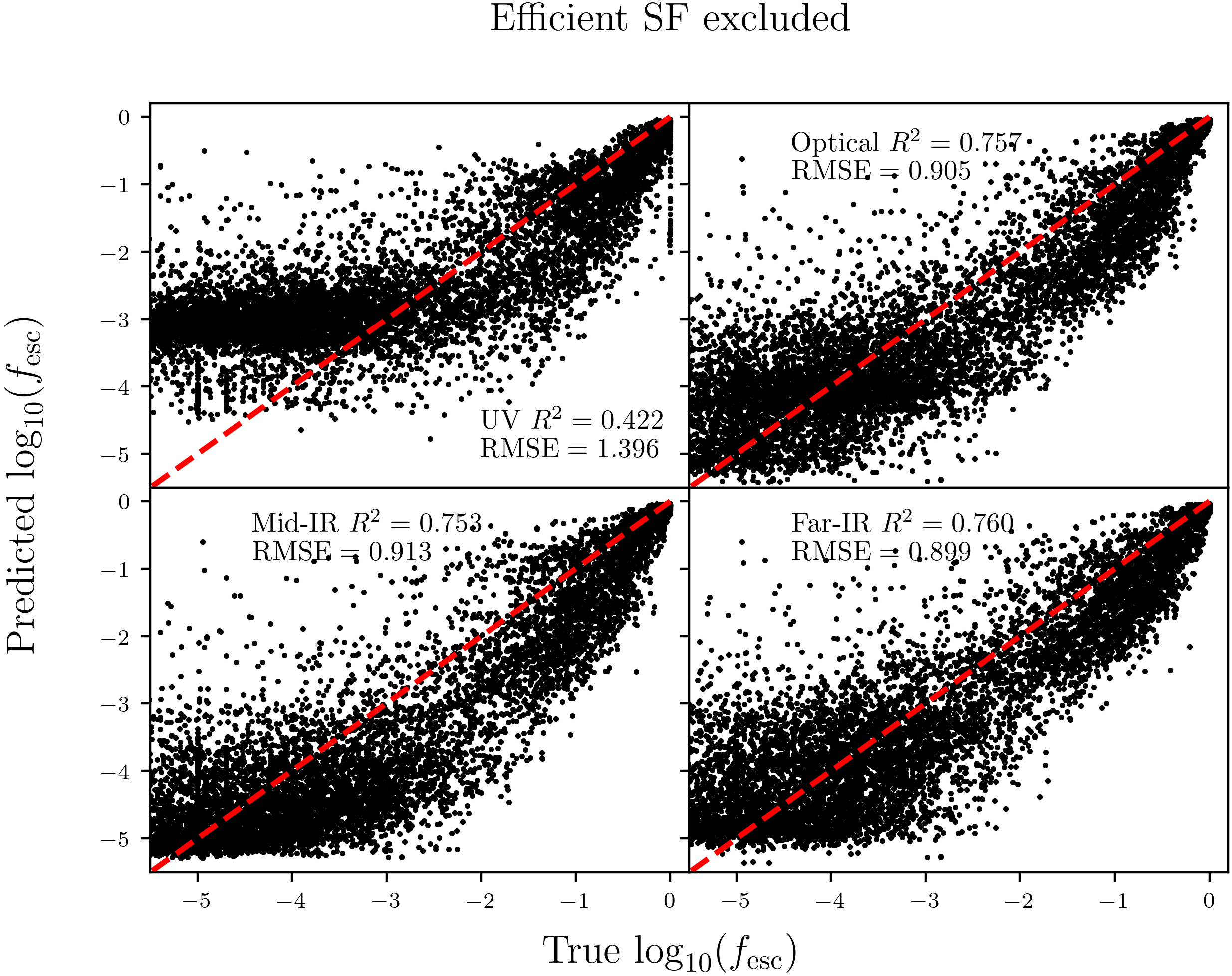}

    \caption{Comparison of true $\log_{10}(f_\mathrm{esc})$ and $\log_{10}(f_\mathrm{esc})$ predicted by leave-one-out Extra Trees regression models. We indicate one-to-one correlation using red dotted lines. $R^2$ and RMSE values for each model are computed and used as metrics for assessing model performance.}
\end{figure*}

\begin{table*}[t]
\tabletypesize{\footnotesize}
\setlength{\manuscripttablewidth}{\linewidth}
    \centering
    \caption{
    Confusion matrices for the UV, optical,
    mid-infrared, and far-infrared leave-one-out classifiers. Leakers are defined as galaxies with $f_{\mathrm{esc}}\geq0.1$.
    The rows of the confusion matrices correspond to true classes while the columns correspond to predicted classes. For each entry, we show both the number of galaxies and normalized percentages. Entries corresponding to correct classifications are bolded.
    }
    \label{tab:loso_classification_confusion}
    
    \footnotesize
    \setlength{\tabcolsep}{10pt}
    \renewcommand{\arraystretch}{1.05}

    \begin{tabular}{llcc}
        \toprule
        & &
        \multicolumn{2}{c}{Predicted class} \\
        \cmidrule(lr){3-4}
        Wavelength range & True class
        & Non-leaker & Leaker \\
        \midrule

        \multicolumn{4}{l}{
            \textit{Excluded simulation: High $\epsilon_\mathrm{ff}$, HN}
        }\\
        \addlinespace[2pt]

        UV
        & Non-leaker
        & $\mathbf{14\,755\ (83.7\%)}$
        & $2\,866\ (16.3\%)$ \\
        & Leaker
        & $910\ (16.3\%)$
        & $\mathbf{4\,684\ (83.7\%)}$ \\

        Optical
        & Non-leaker
        & $\mathbf{14\,027\ (79.6\%)}$
        & $3\,599\ (20.4\%)$ \\
        & Leaker
        & $295\ (5.3\%)$
        & $\mathbf{5\,282\ (94.7\%)}$ \\

        Mid-IR
        & Non-leaker
        & $\mathbf{14\,410\ (81.8\%)}$
        & $3\,216\ (18.2\%)$ \\
        & Leaker
        & $291\ (5.2\%)$
        & $\mathbf{5\,292\ (94.8\%)}$ \\

        Far-IR
        & Non-leaker
        & $\mathbf{12\,817\ (72.8\%)}$
        & $4\,799\ (27.2\%)$ \\
        & Leaker
        & $152\ (2.7\%)$
        & $\mathbf{5\,442\ (97.3\%)}$ \\

        \midrule
        \multicolumn{4}{l}{
            \textit{Excluded simulation: Variable IMF}
        }\\
        \addlinespace[2pt]

        UV
        & Non-leaker
        & $\mathbf{31\,313\ (88.0\%)}$
        & $4\,257\ (12.0\%)$ \\
        & Leaker
        & $117\ (9.5\%)$
        & $\mathbf{1\,121\ (90.5\%)}$ \\

        Optical
        & Non-leaker
        & $\mathbf{33\,636\ (94.5\%)}$
        & $1\,952\ (5.5\%)$ \\
        & Leaker
        & $214\ (17.3\%)$
        & $\mathbf{1\,024\ (82.7\%)}$ \\

        Mid-IR
        & Non-leaker
        & $\mathbf{33\,786\ (94.9\%)}$
        & $1\,802\ (5.1\%)$ \\
        & Leaker
        & $200\ (16.2\%)$
        & $\mathbf{1\,038\ (83.8\%)}$ \\

        Far-IR
        & Non-leaker
        & $\mathbf{34\,690\ (97.5\%)}$
        & $887\ (2.5\%)$ \\
        & Leaker
        & $465\ (37.6\%)$
        & $\mathbf{773\ (62.4\%)}$ \\

        \midrule
        \multicolumn{4}{l}{
            \textit{Excluded simulation: Bursty SF}
        }\\
        \addlinespace[2pt]

        UV
        & Non-leaker
        & $\mathbf{45\,209\ (94.6\%)}$
        & $2\,586\ (5.4\%)$ \\
        & Leaker
        & $455\ (7.7\%)$
        & $\mathbf{5\,418\ (92.3\%)}$ \\

        Optical
        & Non-leaker
        & $\mathbf{45\,173\ (94.5\%)}$
        & $2\,647\ (5.5\%)$ \\
        & Leaker
        & $233\ (4.0\%)$
        & $\mathbf{5\,626\ (96.0\%)}$ \\

        Mid-IR
        & Non-leaker
        & $\mathbf{45\,057\ (94.2\%)}$
        & $2\,758\ (5.8\%)$ \\
        & Leaker
        & $227\ (3.9\%)$
        & $\mathbf{5\,644\ (96.1\%)}$ \\

        Far-IR
        & Non-leaker
        & $\mathbf{45\,563\ (95.3\%)}$
        & $2\,240\ (4.7\%)$ \\
        & Leaker
        & $273\ (4.6\%)$
        & $\mathbf{5\,599\ (95.4\%)}$ \\

        \midrule
        \multicolumn{4}{l}{
            \textit{Excluded simulation: Efficient SF}
        }\\
        \addlinespace[2pt]

        UV
        & Non-leaker
        & $\mathbf{43\,870\ (98.2\%)}$
        & $801\ (1.8\%)$ \\
        & Leaker
        & $184\ (10.3\%)$
        & $\mathbf{1\,609\ (89.7\%)}$ \\

        Optical
        & Non-leaker
        & $\mathbf{44\,158\ (98.8\%)}$
        & $548\ (1.2\%)$ \\
        & Leaker
        & $207\ (11.5\%)$
        & $\mathbf{1\,586\ (88.5\%)}$ \\

        Mid-IR
        & Non-leaker
        & $\mathbf{44\,179\ (98.8\%)}$
        & $521\ (1.2\%)$ \\
        & Leaker
        & $166\ (9.3\%)$
        & $\mathbf{1\,627\ (90.7\%)}$ \\

        Far-IR
        & Non-leaker
        & $\mathbf{44\,131\ (98.8\%)}$
        & $546\ (1.2\%)$ \\
        & Leaker
        & $168\ (9.4\%)$
        & $\mathbf{1\,625\ (90.6\%)}$ \\

        \bottomrule
    \end{tabular}
\end{table*}

\end{appendix}

%%%%%%%%%%%%%%%%%%%%%%%%%%%%%%%%%%%%%%%%%%%%%%%%%%

% Don't change these lines
\label{lastpage}
\end{document}